\documentclass[aps,preprint,onecolumn,floatfix,superscriptaddress,nofootinbib,pra]{revtex4-1}
\usepackage{amsmath}
\usepackage{amssymb}
\usepackage{graphicx,bm}
\usepackage[colorlinks,citecolor=blue]{hyperref}
\hypersetup{pdftitle={Naturally Super-Resonant Dark Matter from Five-Dimensional SO(N) Gauge Symmetry},pdfauthor={Murat Abdughani}}
\usepackage[caption=false]{subfig}
\usepackage{slashed}
\usepackage{ulem}
\usepackage{booktabs}

\newcommand{\mchi}{m_{\chi}}
\newcommand{\mphi}{m_{\Phi}}

\newcommand{\dM}{\delta M}
\newcommand{\al}{\alpha_{4}}
\newcommand{\alOne}{\alpha_{\mathbf{1}}}
\newcommand{\alAdj}{\alpha_{\mathbf{A}}}
\newcommand{\alSym}{\alpha_{\mathbf{S}}}
\newcommand{\SSF}{S_{\mathrm{SF}}}
\newcommand{\Oh}{\Omega h^{2}}
\newcommand{\sv}{\langle\sigma v\rangle}
\newcommand{\be}{\begin{equation}}
\newcommand{\ee}{\end{equation}}

\begin{document}

\title{Naturally Super-Resonant Dark Matter from Five-Dimensional $SO(N)$ Gauge Symmetry}

\author{Murat Abdughani}
\email{mulati@xju.edu.cn}
\affiliation{School of Physical Science and Technology, Xinjiang University, Urumqi 830046, China}

\date{\today}

\begin{abstract}
Super-Resonant Dark Matter (SRDM) combines long-range Sommerfeld enhancement from a light mediator ($m_{A}\ll m_{\chi}$) with a narrow $s$-channel Breit--Wigner resonance ($m_{\Phi}\simeq 2m_{\chi}$), generating a factorized cross-section enhancement that induces early kinetic decoupling and strong relic-abundance suppression. Existing phenomenological SRDM studies impose both the $2:1$ mass degeneracy and the mediator mass hierarchy by hand and face an Abelian coupling ceiling that restricts strong self-interactions to $\mathcal{O}(100)\,\mathrm{GeV}$. We present an ultraviolet-complete framework based on a five-dimensional (5D) gauged $SO(N)$ symmetry compactified on the orbifold $S^{1}/(\mathbb{Z}_{2}\times\mathbb{Z}_{2}')$ for general $N\ge 3$. The first Kaluza--Klein (KK) fundamental fermion $\chi^{(1)}\in\mathbf{N}$ ($m_{\chi}=1/R$) provides KK-parity-stabilized Dirac dark matter; the zero-mode $SO(N)$ gauge bosons $A_{\mu}^{a(0)}$ acquire a small brane-localized mass $m_{A}\ll 1/R$ and mediate a Casimir-amplified attractive Yukawa force in the $SO(N)$-singlet channel; and the second KK mode of a $(-,-)$ bulk $SO(N)$-singlet pseudoscalar $\Phi^{(2)}$ naturally satisfies $m_{\Phi^{(2)}}=2/R=2m_{\chi}$ at tree level with an unsuppressed $s$-wave ($^{1}S_{0}$) coupling. Solving the general-$N$ coupled Boltzmann equations across $SO(3)$, $SO(4)$, and $SO(6)$ for six Standard Model (SM) portal configurations ($\nu\bar{\nu}$, $\gamma\gamma$, $b\bar{b}$, $W^{+}W^{-}$, mixed $\nu\bar{\nu}+\gamma\gamma$, and all 14 two-body SM channels simultaneously), we find relic-density suppressions down to $\Omega h^{2}_{\mathrm{cBE}}/\Omega h^{2}_{\mathrm{nBE}}\sim 10^{-10}$ and $266$ viable Planck-band benchmarks ($0.10\le \Omega h^{2}_{\mathrm{cBE,tot}}\le 0.14$) satisfying BBN, direct-detection, total Planck CMB, and unitarity bounds. We identify two distinct regimes governed by Sommerfeld detuning, highlight benchmarks testable at XLZD/DARWIN and CTA, and demonstrate the visible-portal CMB-versus-SIDM tension.
\end{abstract}

\maketitle

\tableofcontents
\clearpage

\section{Introduction}
\label{sec:intro}

Precision cosmological observations establish that non-baryonic dark matter (DM) accounts for $\Omega_{\mathrm{DM}} h^{2} = 0.120 \pm 0.001$ of the present energy budget of the Universe~\cite{Planck2018}. Thermal freeze-out of weakly interacting massive particles (WIMPs)~\cite{LeeWeinberg1977,Jungman1996,Bertone2005,Steigman2012} remains one of the most compelling mechanisms for generating this relic abundance. In standard freeze-out calculations, elastic scattering with the thermal bath is assumed to keep DM in kinetic equilibrium well after chemical decoupling, allowing the relic density to be computed from the first moment of the Boltzmann equation---the conventional number-density Boltzmann equation (nBE)~\cite{GondoloGelmini1991,EdsjoGondolo1997}.

However, when the DM pair-annihilation cross section exhibits a sharp low-velocity enhancement---either via the long-range Sommerfeld effect~\cite{Sommerfeld1931,Hisano2004,Hisano2005,Cirelli2007,ArkaniHamed2009,Slatyer2010,Feng2010,Cassel2010,Beneke2015,vonHarling2014,Harz2018} or via an $s$-channel narrow Breit--Wigner resonance~\cite{Feldman2009,Ibe2009,GuoWu2009,DuchGrzadkowski2017}---chemical and kinetic decoupling~\cite{BringmannHofmann2007,Bringmann2009,Gondolo2012} become intertwined~\cite{Binder2017,AlaMattinen2020,Binder2021DRAKE,Abe2020}. When both mechanisms operate simultaneously, Beneke et al.~\cite{Beneke2023} demonstrated via potential non-relativistic dark matter (PNRDM) effective field theory, hard-scale effective theory (HSET), and time-like Wilson lines $Y_{w}(x_{0})$ that all non-factorizable soft exchanges cancel at leading power in the small-velocity and narrow-width expansions. Consequently, the annihilation cross section factorizes cleanly into the product of a hard matching coefficient, the Breit--Wigner resonance factor $R(v)$, and the Sommerfeld factor $S_{\mathrm{SF}}(v)$---defining the Super-Resonant Dark Matter (SRDM) regime.

In Refs.~\cite{Abdughani2025PRD,TangAbdughani2026JHEP}, the cosmological and astrophysical phenomenology of this factorized Super-Resonant Enhancement Factor ($\mathrm{SREF} = S_{\mathrm{SF}}(v)\,R(v)$) was systematically explored using coupled Boltzmann equations (cBEs) implemented in \texttt{DRAKE}~\cite{Binder2021DRAKE}. Two central results emerged:
\begin{enumerate}
    \item In the neutrinophilic SRDM scenario~\cite{Abdughani2025PRD}, early kinetic decoupling triggers post-freeze-out re-annihilation that suppresses the relic abundance by up to seven orders of magnitude ($\Omega h^{2}_{\mathrm{cBE}}/\Omega h^{2}_{\mathrm{nBE}} \sim 10^{-7}$), identifying a viable mass window of $\mathcal{O}(100)\,\mathrm{GeV}$--$\mathcal{O}(10)\,\mathrm{TeV}$ bounded from below by neutrino telescopes~\cite{ANTARES2020,SuperK2020,IceCube2023,KM3NeT2025} and cosmic neutrino background ($y_{\nu}$) distortions (probed by future high-resolution surveys such as CMB-HD~\cite{Sehgal2019,CMBHD2022}) and from above by Cosmic Microwave Background (CMB) bounds~\cite{Planck2018,Slatyer2016I,Slatyer2016II} on electroweak bremsstrahlung~\cite{Cirelli2011PPPC}.
    \item In the dark-sector self-interacting SRDM scenario~\cite{TangAbdughani2026JHEP}, the factorized self-scattering viscosity cross section $\sigma_{\mathrm{SI}} \propto R(v)\,S_{\mathrm{SF}}^{2}(v)$ simultaneously fits dwarf galaxies, low-surface-brightness (LSB) spirals, and galaxy clusters for $m_{\chi} \simeq 110\,\mathrm{GeV}$ (best-fit resonance velocity $v_{\mathrm{res}} = 1950\,\mathrm{km/s}$), addressing small-scale structure puzzles~\cite{SpergelSteinhardt2000,TulinYuZurek2013,Kaplinghat2016,TulinYu2018} and pushing resonant SIDM an order of magnitude heavier than prior single-enhancement models~\cite{Chu2019,Chu2020}.
\end{enumerate}

Despite these phenomenological successes, existing SRDM benchmarks leave three fundamental theoretical puzzles unanswered. First, both the $2:1$ mass relation $m_{V}\simeq 2m_{\chi}$ (with $|\delta M|/m_{\chi} \ll 1$) and the light mediator hierarchy $m_{A} \ll m_{\chi}$ (near a Sommerfeld zero-energy pole $m_{A}\simeq 6\alpha_{A} m_{\chi}/(n^{2}\pi^{2})$) are imposed by hand in an effective Lagrangian without symmetry protection. Second, in an Abelian $U(1)_{D}$ dark sector, preventing thermal over-depletion via $\chi\bar{\chi}\to A A$ caps $\alpha_{A}$ at a value too small to achieve $\sigma_{\mathrm{SI}}/m_{\chi}\sim 0.1$--$1\,\mathrm{cm}^{2}/\mathrm{g}$ in the multi-TeV regime~\cite{TangAbdughani2026JHEP}, where non-Abelian gauge structures were specifically highlighted as a promising resolution. Third, as noted in Ref.~\cite{Abdughani2025PRD}, replacing a vector resonance with a pure scalar resonance causes the one-loop decay $A\to\nu\bar{\nu}$ to vanish by the Ward identity, risking a Big Bang Nucleosynthesis (BBN) lifetime problem for $A$~\cite{Jedamzik2006,Kawasaki2018}; moreover, a complete UV-grounded survey of all detectable Standard Model (SM) final states---including monochromatic $\gamma\gamma$ lines~\cite{FermiLines2015,HESSLines2018,CTALines2024}, continuum $\gamma$-rays~\cite{FermiDwarf2015,MAGICFermi2016,CTAGC2021,HESSIGS2022,McDaniel2024}, cosmic rays~\cite{AMS2021}, neutrinos~\cite{ANTARES2020,IceCube2023,KM3NeT2025}, and direct detection~\cite{LZ2023,XENONnT2023,PandaX4T2025,LZ2025,XLZD2025}---has not yet been performed.

In this paper, we address all three problems simultaneously by embedding SRDM into a five-dimensional (5D) gauged $SO(N)$ theory on the orbifold $S^{1}/(\mathbb{Z}_{2}\times\mathbb{Z}_{2}')$ for general $N \ge 3$. Building upon the rich literature of 5D orbifold compactifications~\cite{Kawamura2001,Barbieri2001,HallNomura2001} and universal extra dimensions (UED) with KK-parity-stabilized dark matter~\cite{Appelquist2001,ChengMatchevSchmaltz2002,ChengFengMatchev2002,ServantTait2003,HooperProfumo2007}, where 5D KK towers have recently been used to obtain Abelian Breit--Wigner resonant dark matter naturally~\cite{LeeTsai2026}, our construction goes substantially further by uniting: (i) the orbifold KK mass ratio $m_{\Phi^{(2)}}=2m_{\chi^{(1)}}$ for an unsuppressed $s$-wave ($^{1}S_{0}$) $SO(N)$-singlet pseudoscalar resonance $\Phi^{(2)}$; (ii) a light zero-mode $SO(N)$ gauge boson $A_{\mu}^{a(0)}$ providing Casimir-amplified non-Abelian Sommerfeld enhancement $\alpha_{\mathbf{1}}=\frac{N-1}{2}T_{F}\alpha_{4}$ that scales linearly with $N$ and breaks the Abelian relic ceiling by $\sqrt{N-1}$; (iii) brane-localized $SO(N)$ breaking generating both $m_{A}\ll 1/R$ and a tiny kinetic mixing $\epsilon_{\mathrm{eff}}$ that cleanly solves the BBN lifetime constraint; and (iv) an exhaustive $105{,}000$-point numerical study of pure and mixed SM portals using a validated standalone Python cBE solver.

The remainder of this paper is organized as follows. In Sec.~\ref{sec:model}, we construct the 5D gauged $SO(N)$ bulk and brane action, derive the exact KK mode expansions and 4D tree-level couplings, explain why a zero-mode vector $A_{\mu}^{a(0)}$ paired with a $(-,-)$ singlet pseudoscalar $\Phi^{(2)}$ is uniquely selected over Hosotani scalar alternatives, and summarize the $SO(N)$ Casimir eigenvalues and two-body potential decomposition $\mathbf{N}\otimes\mathbf{N}=\mathbf{1}\oplus\mathbf{A}\oplus\mathbf{S}$ (with complete first-principles derivations and explicit $SO(3)$ and $SO(4)$ matrix examples collected in Appendix~\ref{app:son_examples}). In Sec.~\ref{sec:loops_widths}, we compute the one-loop 5D radiative mass splittings $\delta M$, all dark-sector and SM partial decay widths, and the BBN decay rate of $A_{\mu}^{a(0)}$. In Sec.~\ref{sec:sref_cbe}, we derive the exact factorized non-Abelian SREF, verify $s$-wave partial-wave unitarity, derive the non-resonant $\chi\bar{\chi}\to A^{(0)}A^{(0)}$ rate and its $\sqrt{N-1}$ ceiling breakthrough, and formulate the general-$N$ cBEs. In Sec.~\ref{sec:portals}, we classify all 14 two-body SM final states and observational bounds. In Sec.~\ref{sec:numerical}, we present our $105{,}000$-point numerical results across six portal datasets, benchmark tables, and multi-messenger phenomenology. We conclude in Sec.~\ref{sec:conclusion}.

\section{Five-Dimensional Gauged \texorpdfstring{$SO(N)$}{SO(N)} Model on \texorpdfstring{$S^{1}/(\mathbb{Z}_{2}\times\mathbb{Z}_{2}')$}{S1/(Z2 x Z2')}}
\label{sec:model}

\subsection{Orbifold Geometry and Parity Assignments}

We consider a flat five-dimensional spacetime with coordinates $x^{M} = (x^{\mu}, y)$, where $\mu = 0,1,2,3$ labels the 4D Minkowski coordinates (metric signature $(+,-,-,-,-)$) and the fifth coordinate $y$ is compactified on the orbifold $S^{1}/(\mathbb{Z}_{2}\times\mathbb{Z}_{2}')$ of radius $R$~\cite{Kawamura2001,Barbieri2001,HallNomura2001}. The fundamental physical interval is $y \in [0, \pi R/2]$, bounded by two 4D fixed-point branes at $y = 0$ and $y = \pi R/2$. The hard Kaluza--Klein mass scale is
\be
M_{\mathrm{KK}} \equiv \frac{1}{R}\,.
\ee
Every 5D bulk field carries two orbifold parities $(P, P') \in \{+,-\}\times\{+,-\}$ corresponding to reflections across $y=0$ ($y \to -y$) and $y=\pi R/2$ ($y' \to -y'$, where $y' = y - \pi R/2$). The four orthogonal parity eigenfunctions on $[0, \pi R/2]$, normalized such that $\frac{2}{\pi R}\int_{0}^{\pi R/2} f_{n}(y)f_{m}(y)\,dy = \delta_{nm}$ (for $n \ge 1$) and $f_{0}(y)=1$, are:
\begin{align}
(+,+): &\quad f_{2n}^{(+,+)}(y) = \sqrt{2}\,\cos\!\left(\frac{2n y}{R}\right)\quad (n\ge 1), \quad f_{0}^{(+,+)}(y) = 1, & m_{2n} &= \frac{2n}{R}, \label{eq:mode_pp}\\
(-,-): &\quad f_{2n}^{(-,-)}(y) = \sqrt{2}\,\sin\!\left(\frac{2n y}{R}\right)\quad (n\ge 1), & m_{2n} &= \frac{2n}{R}, \label{eq:mode_mm}\\
(+,-): &\quad f_{2n+1}^{(+,-)}(y) = \sqrt{2}\,\cos\!\left(\frac{(2n+1) y}{R}\right)\quad (n\ge 0), & m_{2n+1} &= \frac{2n+1}{R}, \label{eq:mode_pm}\\
(-,+): &\quad f_{2n+1}^{(-,+)}(y) = \sqrt{2}\,\sin\!\left(\frac{(2n+1) y}{R}\right)\quad (n\ge 0), & m_{2n+1} &= \frac{2n+1}{R}. \label{eq:mode_mp}
\end{align}
Notice two structural advantages of $S^{1}/(\mathbb{Z}_{2}\times\mathbb{Z}_{2}')$ over the simpler $S^{1}/\mathbb{Z}_{2}$ orbifold:
\begin{enumerate}
    \item A $(+,+)$ bulk gauge boson $A_{\mu}^{a}(x,y)$ has only even KK modes ($m = 0, 2/R, 4/R, \dots$). There is no $1/R$ gauge mode degenerate with the lightest DM fermion $\chi^{(1)}$, eliminating unwanted gauge-fermion coannihilation at tree level.
    \item A $(-,-)$ bulk scalar $\Phi(x,y)$ has no massless zero mode, and its lightest physical excitation $\Phi^{(2)}$ automatically sits at $m_{\Phi^{(2)}} = 2/R = 2 m_{\chi^{(1)}}$ without any ad-hoc mass tuning.
\end{enumerate}

The bulk field content consists of three 5D fields transforming under a gauged dark $SO(N)$ symmetry ($N \ge 3$):
\begin{itemize}
    \item The 5D $SO(N)$ gauge field $A_{M}^{a}(x,y) = (A_{\mu}^{a}, A_{5}^{a})$ in the adjoint representation $\mathbf{Adj}$ of dimension $d_{G} = \frac{N(N-1)}{2}$, with parities $A_{\mu}^{a}\sim (+,+)$ and $A_{5}^{a}\sim (-,-)$. All $A_{5}^{a(2n)}$ ($n\ge 1$) are eaten via the 5D Higgs mechanism to become the longitudinal components of the massive KK gauge bosons $A_{\mu}^{a(2n)}$, leaving no massless $A_{5}^{(0)}$.
    \item A 5D bulk Dirac fermion $\Psi(x,y) = \Psi_{L}(x,y) + \Psi_{R}(x,y)$ in the fundamental representation $\mathbf{N}$ of $SO(N)$, with chiral parities $\Psi_{L}\sim (+,-)$ and $\Psi_{R}\sim (-,+)$. Its lightest KK excitation $\chi^{(1)}$ has tree-level mass $m_{\chi} = 1/R$ and is stabilized by unbroken KK parity $(-1)^{n_{\mathrm{KK}}}$~\cite{ChengFengMatchev2002,ServantTait2003,HooperProfumo2007}.
    \item A 5D bulk real $SO(N)$-singlet pseudoscalar $\Phi(x,y) \in \mathbf{1}$ with parities $(-,-)$, whose lightest mode $\Phi^{(2)}$ has tree-level mass $m_{\Phi^{(2)}} = 2/R = 2m_{\chi}$.
\end{itemize}
The complete bulk spectrum and physical roles are summarized in Table~\ref{tab:fields}.

\begin{table}[htbp]
\centering
\caption{Bulk field content, $SO(N)$ representations, orbifold parities $(P,P')$ on $S^{1}/(\mathbb{Z}_{2}\times\mathbb{Z}_{2}')$, tree-level Kaluza--Klein mass spectra, and physical roles in the 5D gauged $SO(N)$ SRDM model.}
\label{tab:fields}
\footnotesize
\setlength{\tabcolsep}{5pt}
\renewcommand{\arraystretch}{1.28}
\resizebox{\textwidth}{!}{%
\begin{tabular}{@{}l c c c l@{}}
\hline\hline
5D Bulk Field & $SO(N)$ Rep & $(P, P')$ & Tree-Level Masses & Physical Role \\
\hline
$A_{\mu}^{a}(x,y)$ & $\mathbf{Adj}$ & $(+,+)$ & $0,\; \frac{2}{R},\; \frac{4}{R},\;\dots$ & \parbox[t]{7.8cm}{\raggedright $A_{\mu}^{a(0)}$: light Sommerfeld mediator ($m_{A}\ll 1/R$); $A_{\mu}^{a(2)}$: companion $p$-wave axial-vector\strut} \\[2pt]
$A_{5}^{a}(x,y)$ & $\mathbf{Adj}$ & $(-,-)$ & $\frac{2}{R},\; \frac{4}{R},\;\dots$ & \parbox[t]{7.8cm}{\raggedright Eaten by $A_{\mu}^{a(2n)}$ for $n\ge 1$ (no zero mode)\strut} \\[2pt]
$\Psi_{L}(x,y)$ & $\mathbf{N}$ & $(+,-)$ & $\frac{1}{R},\; \frac{3}{R},\; \frac{5}{R},\;\dots$ & \parbox[t]{7.8cm}{\raggedright Left-handed component of KK-parity-stable Dirac DM $\chi^{(1)}$ ($m_{\chi}=1/R$)\strut} \\[2pt]
$\Psi_{R}(x,y)$ & $\mathbf{N}$ & $(-,+)$ & $\frac{1}{R},\; \frac{3}{R},\; \frac{5}{R},\;\dots$ & \parbox[t]{7.8cm}{\raggedright Right-handed component of Dirac DM $\chi^{(1)}$ ($g_{\chi}=2N$ per particle)\strut} \\[2pt]
$\Phi(x,y)$ & $\mathbf{1}$ & $(-,-)$ & $\frac{2}{R},\; \frac{4}{R},\;\dots$ & \parbox[t]{7.8cm}{\raggedright $\Phi^{(2)}$: unsuppressed $s$-wave ($^{1}S_{0}$) $2:1$ Breit--Wigner resonance ($m_{\Phi^{(2)}}=2/R$)\strut} \\
\hline\hline
\end{tabular}%
}
\end{table}

\subsection{Why Zero-Mode Vector \texorpdfstring{$A_{\mu}^{a(0)}$}{A(0)} Is Uniquely Selected Over Hosotani \texorpdfstring{$A_{5}^{(0)}$}{A5(0)}}

Before writing the action, it is instructive to explain why we select the light zero-mode vector $A_{\mu}^{a(0)}$ as the Sommerfeld mediator rather than an extra-dimensional Hosotani (Gauge--Higgs) scalar zero mode $A_{5}^{(0)}$~\cite{Hosotani1983}:
\begin{enumerate}
    \item Wrong non-relativistic potential: In 5D, the fifth component of the covariant derivative $\bar{\Psi}\,i\Gamma^{5}D_{5}\Psi$ (with $\Gamma^{5}=-i\gamma_{5}$) produces a pseudoscalar coupling $\bar{\Psi}\gamma_{5}\Psi A_{5}$. In the non-relativistic limit, pseudoscalar exchange yields a spin-dependent $1/r^{3}$ tensor potential rather than an attractive $1/r$ Yukawa potential, so it cannot generate $s$-wave Sommerfeld enhancement.
    \item Vanishing diagonal KK overlap: Because $A_{5}^{(0)}$ is constant in $y$, its diagonal overlap between $\chi_{L}^{(1)}(y)\propto\cos(y/R)$ and $\chi_{R}^{(1)}(y)\propto\sin(y/R)$ vanishes identically over the full orbifold $[-\pi R/2,\pi R/2]$ because the integrand is odd under $P$ ($y\to -y$).
    \item Destruction of the $2:1$ mass ratio: Turning on a Hosotani Wilson-line VEV $\langle A_{5}^{(0)}\rangle \neq 0$ shifts all charged KK fermion masses as $m_{n}\to (n+\alpha_{\mathrm{W}})/R$ while leaving neutral modes unshifted, destroying $m^{(2)}=2m^{(1)}$ unless $\alpha_{\mathrm{W}}\ll 1$.
\end{enumerate}
Selecting $A_{\mu}^{a}\sim (+,+)$ with a small brane-localized mass $m_{A}\ll 1/R$ avoids all three obstructions while preserving exact tree-level $m_{\Phi^{(2)}}=2m_{\chi^{(1)}}$.

\subsection{5D Bulk Action and Exact 4D Kaluza--Klein Reduction}

The 5D bulk Lagrangian invariant under 5D $SO(N)$ gauge symmetry and orbifold parities $(P,P')$ is
\be
\mathcal{L}_{5\mathrm{D}} = -\frac{1}{4} F_{MN}^{a} F^{aMN} + \bar{\Psi}\,i\Gamma^{M} D_{M}\Psi + \frac{1}{2}(\partial_{M}\Phi)(\partial^{M}\Phi) - \frac{1}{2}m_{5,\Phi}^{2}\Phi^{2} - i y_{5}\,\bar{\Psi}\gamma_{5}\Psi\,\Phi\,,
\label{eq:L5D}
\ee
where $D_{M} = \partial_{M} - i g_{5} A_{M}^{a} T^{a}$, $F_{MN}^{a} = \partial_{M}A_{N}^{a} - \partial_{N}A_{M}^{a} + g_{5} f^{abc} A_{M}^{b} A_{N}^{c}$, $\Gamma^{\mu}=\gamma^{\mu}$, $\Gamma^{5}=-i\gamma_{5}$, and $T^{a}$ are the $SO(N)$ generators in the fundamental representation $\mathbf{N}$ normalized by $\mathrm{Tr}_{\mathbf{N}}(T^{a}T^{b}) = T_{F}\delta^{ab}$. Here $m_{5,\Phi}^{2} \ll 1/R^{2}$ is an optional shift-symmetry-breaking bulk mass parameter (which vanishes identically in the pure shift-symmetric limit, $m_{5,\Phi}=0$). Note that a bulk Dirac mass term $m_{5,\Psi}\bar{\Psi}\Psi$ is strictly forbidden by orbifold parity because $\Psi_{L}\sim (+,-)$ and $\Psi_{R}\sim (-,+)$ have opposite parities under both $P$ and $P'$, whereas the pseudoscalar Yukawa coupling $-iy_{5}\bar{\Psi}\gamma_{5}\Psi\Phi$ is completely invariant because $\bar{\Psi}_{L}\Psi_{R} \sim (-,-)$ matches $\Phi \sim (-,-)$.

Integrating Eq.~\eqref{eq:L5D} over $y\in[0,\pi R/2]$ with the normalized KK mode expansions~\eqref{eq:mode_pp}--\eqref{eq:mode_mp} and defining the 4D dimensionless couplings
\be
g_{4} \equiv \frac{g_{5}}{\sqrt{\pi R/2}}\,, \qquad y_{4} \equiv \frac{y_{5}}{\sqrt{\pi R/2}}\,, \qquad \alpha_{4} \equiv \frac{g_{4}^{2}}{4\pi}\,, \qquad \alpha_{y} \equiv \frac{y_{4}^{2}}{4\pi}\,,
\label{eq:4D_couplings}
\ee
we evaluate the three relevant overlap integrals explicitly:
\begin{enumerate}
    \item Zero-mode Sommerfeld vector $A_{\mu}^{a(0)}$: Since $f_{0}^{(+,+)}(y)=1$, both chiralities have identical unit overlap $\frac{2}{\pi R}\int_{0}^{\pi R/2} 2\cos^{2}(y/R)\,dy = \frac{2}{\pi R}\int_{0}^{\pi R/2} 2\sin^{2}(y/R)\,dy = 1$, yielding a pure vector coupling:
    \be
    \mathcal{L}_{A\chi\chi} = g_{4}\,\bar{\chi}^{(1)}\gamma^{\mu} T^{a}\chi^{(1)}\,A_{\mu}^{a(0)}\,.
    \label{eq:L_A_chichi}
    \ee
    In the non-relativistic limit this generates an unsuppressed $s$-wave Yukawa potential $V_{R}(r) = -\frac{\alpha_{R}}{r}e^{-m_{A}r}$.
    \item Second KK $SO(N)$-singlet pseudoscalar $\Phi^{(2)}$: Using $2\cos(y/R)\sin(y/R) = \sin(2y/R)$, the overlap integral evaluates to
    \begin{equation}
    \begin{split}
    &\frac{2}{\pi R}\int_{0}^{\pi R/2} \!\left[\sqrt{2}\cos\!\left(\frac{y}{R}\right)\right]\!\left[\sqrt{2}\sin\!\left(\frac{y}{R}\right)\right]\!\left[\sqrt{2}\sin\!\left(\frac{2y}{R}\right)\right] dy \\
    &\qquad = \frac{1}{\sqrt{2}}\left[\frac{2}{\pi R}\int_{0}^{\pi R/2}\!2\sin^{2}\!\left(\frac{2y}{R}\right)dy\right] = \frac{1}{\sqrt{2}}\,.
    \end{split}
    \end{equation}
    This produces an exact, unsuppressed pure pseudoscalar interaction in the $SO(N)$-singlet channel:
    \be
    \mathcal{L}_{\Phi\chi\chi} = -i\frac{y_{4}}{\sqrt{2}}\,\bar{\chi}^{(1)}\gamma_{5}\chi^{(1)}\,\Phi^{(2)}\,.
    \label{eq:L_Phi_chichi}
    \ee
    Because $\bar{v}(p_{2})\gamma_{5}u(p_{1}) \neq 0$ at zero relative velocity, $\Phi^{(2)}$ mediates an unsuppressed $s$-wave ($^{1}S_{0}$) Breit--Wigner resonance directly in the maximally attractive $SO(N)$-singlet channel.
    \item Companion second KK gauge boson $V_{\mu}^{a(2)} \equiv A_{\mu}^{a(2)}$: Using $\cos^{2}(y/R) = \frac{1+\cos(2y/R)}{2}$ and $\sin^{2}(y/R) = \frac{1-\cos(2y/R)}{2}$, the left-handed and right-handed overlaps with $f_{2}^{(+,+)}(y)=\sqrt{2}\cos(2y/R)$ have equal magnitudes and opposite signs: $+\frac{1}{\sqrt{2}}$ for $\chi_{L}^{(1)}$ and $-\frac{1}{\sqrt{2}}$ for $\chi_{R}^{(1)}$. Therefore,
    \be
    \mathcal{L}_{V\chi\chi} = -\frac{g_{4}}{\sqrt{2}}\,\bar{\chi}^{(1)}\gamma^{\mu}\gamma_{5} T^{a}\chi^{(1)}\,V_{\mu}^{a(2)}\,.
    \label{eq:L_V_chichi}
    \ee
    On the $V_{\mu}^{a(2)}$ pole, the timelike $\mu=0$ component is forbidden by spin-1 transversality ($q^{\mu}\epsilon_{\mu}(q)=0$), leaving only the spatial axial current ($^{3}P_{1}$), which is $p$-wave suppressed ($\propto v^{2}$) and transforms in the weakly attractive adjoint channel $\mathbf{A}$ (whose coupling does not grow with $N$). Thus $\Phi^{(2)}$ cleanly dominates all low-velocity super-resonant dynamics.
\end{enumerate}

\subsection{Brane-Localized \texorpdfstring{$SO(N)$}{SO(N)} Breaking and Standard Model Portals}

Standard Model fields are localized on the $y=0$ brane. Because $\Phi(x,y)\sim (-,-)$ vanishes identically at both fixed points ($\Phi(x,0) = \Phi(x,\pi R/2) = 0$), $\Phi^{(2)}$ cannot couple directly to brane fields without a $y$-derivative. Instead, its normal derivative is non-vanishing on the brane:
\be
\left.\partial_{5}\Phi(x,y)\right|_{y=0} = \frac{2}{R}\frac{2}{\sqrt{\pi R}}\,\Phi^{(2)}(x) = \frac{4}{\sqrt{\pi}}\,m_{\chi}^{3/2}\,\Phi^{(2)}(x)\,.
\label{eq:d5Phi}
\ee
This geometric boundary condition provides a natural suppression factor for all brane-localized SM portals: every coupling of $\Phi^{(2)}$ to SM operators is automatically suppressed by powers of $(m_{\chi}/\Lambda)$, naturally generating narrow resonance widths $\Gamma_{\Phi^{(2)}}\ll m_{\Phi^{(2)}}$ without unnaturally tiny Lagrangian parameters.

To give the zero-mode gauge bosons $A_{\mu}^{a(0)}$ a small mass $m_{A}\ll 1/R$ and allow them to decay cleanly before BBN, we introduce a brane-localized $SO(N)$-breaking Higgs sector $\Sigma_{B}$ at $y=0$ with small vacuum expectation value $v_{B}\ll 1/R$ (e.g., $N-1$ vectors breaking $SO(N)$ completely so all $d_{G}=\frac{N(N-1)}{2}$ zero-mode gauge bosons acquire a common mass $m_{A}\sim g_{4} v_{B}\ll m_{\chi}$). Crucially, $\Sigma_{B}$ also permits the gauge-invariant dimension-5 kinetic-mixing portal~\cite{Holdom1986,Pospelov2008,Fabbrichesi2020} on the brane:
\be
\mathcal{L}_{\mathrm{brane}}\supset \delta(y)\,\frac{c_{B}}{\Lambda}\,\Sigma_{B}^{a}\,F_{\mu\nu}^{a}B^{\mu\nu} \;\longrightarrow\; -\frac{\epsilon_{\mathrm{eff}}}{2}\,F_{\mu\nu}^{a(0)}F^{\mu\nu}_{\mathrm{em}}\,, \qquad \epsilon_{\mathrm{eff}} \sim \frac{c_{B} v_{B}}{\Lambda}\,.
\label{eq:kin_mix}
\ee
This resolves the BBN Ward-identity obstruction identified in Footnote~1 of Ref.~\cite{Abdughani2025PRD}: even though $\Phi^{(2)}$ is a pseudoscalar, $A_{\mu}^{a(0)}$ decays directly into $e^{+}e^{-}$ well before BBN for $\epsilon_{\mathrm{eff}} \gtrsim 2\times 10^{-11}\sqrt{100\,\mathrm{MeV}/m_{A}}$, safely below current liquid-xenon direct-detection limits~\cite{LZ2023,XENONnT2023,PandaX4T2025,LZ2025}.

\subsection{\texorpdfstring{$SO(N)$}{SO(N)} Two-Body Potential Decomposition and Singlet Enhancement}

With the fundamental generators normalized by $\mathrm{Tr}_{\mathbf{N}}(T^{a}T^{b})=T_{F}\delta^{ab}$ (we set $T_{F}=1$ in our numerical scans), the quadratic Casimir invariant of the fundamental representation $\mathbf{N}$ is $C_{2}(\mathbf{N}) = \frac{N-1}{2}T_{F}$. Because the fundamental representation of $SO(N)$ is real ($\bar{\mathbf{N}}\cong\mathbf{N}$), a $\chi_{i}\bar{\chi}_{j}$ pair decomposes into three irreducible channels, $\mathbf{N}\otimes\mathbf{N}=\mathbf{1}\oplus\mathbf{A}\oplus\mathbf{S}$ (singlet, antisymmetric/adjoint, and symmetric traceless), with static Yukawa potentials $V_{R}(r) = -\frac{\alpha_{R}}{r}e^{-m_{A}r}$ governed by the effective couplings
\be
\alOne = +\frac{N-1}{2}\,T_{F}\,\al\,, \qquad \alAdj = +\frac{1}{2}\,T_{F}\,\al\,, \qquad \alSym = -\frac{1}{2}\,T_{F}\,\al\,.
\label{eq:alpha_summary}
\ee
The singlet $\mathbf{1}$ is therefore the only channel whose Sommerfeld attraction grows linearly with $N$, and it is precisely the channel that couples at tree level to the second KK $s$-wave resonance $\Phi^{(2)}$. Consequently, the $n$-th zero-energy Sommerfeld resonance condition in the Hulth\'en approximation shifts to
\be
m_{A}^{\mathrm{res}}(n) = \frac{6\,\alOne\,\mchi}{n^{2}\pi^{2}} = \frac{3(N-1)\,T_{F}\,\al\,\mchi}{n^{2}\pi^{2}}\,, \qquad n = 1, 2, 3, \dots
\label{eq:SF_pole}
\ee
The first-principles derivation of Eqs.~\eqref{eq:alpha_summary}--\eqref{eq:SF_pole} via the $SO(N)$ Fierz identity, together with explicit matrix checks for $SO(3)$ and $SO(4)$, is provided in Appendix~\ref{app:son_examples}.

\section{One-Loop Radiative Mass Splittings and Decay Widths}
\label{sec:loops_widths}

\subsection{One-Loop 5D Radiative Splitting \texorpdfstring{$\delta M = m_{\Phi^{(2)}} - 2 m_{\chi}$}{delta M = mPhi(2) - 2 mchi}}

At tree level with $m_{5,\Phi}=0$, the orbifold boundary conditions guarantee $m_{\Phi^{(2)}} = 2/R = 2 m_{\chi^{(1)}}$ exactly. At one loop, KK-number-violating brane-localized kinetic terms are radiatively induced at the fixed points $y=0,\pi R/2$, lifting the degeneracy in a calculable manner~\cite{ChengMatchevSchmaltz2002,LeeTsai2026}.

For the first KK Dirac fermion $\chi^{(1)} \in \mathbf{N}$, 5D Lorentz invariance causes the non-local finite bulk winding-mode shift to vanish at one loop, leaving the fixed-point logarithmic renormalization from the bulk $SO(N)$ gauge and $\Phi$ Yukawa loops:
\be
\frac{\delta m_{\chi^{(1)}}}{\mchi} = \left[\frac{9}{4}\,C_{2}(\mathbf{N})\,\frac{g_{4}^{2}}{16\pi^{2}} - \frac{3}{8}\,\frac{y_{4}^{2}}{16\pi^{2}}\right]\ln\!\left(\frac{\Lambda^{2}}{\mu^{2}}\right)
= \left[\frac{9(N-1)T_{F}}{32\pi}\,\al - \frac{3}{32\pi}\,\alpha_{y}\right]\ln\!\left(\frac{\Lambda^{2}}{\mu^{2}}\right)\,,
\label{eq:dm_chi}
\ee
where $\Lambda$ is the 5D UV cutoff (typically $\Lambda R \sim 5$--$20$, so $\ln(\Lambda^{2}/\mu^{2})\sim 3$--$6$).

For the second KK pseudoscalar $\Phi^{(2)}$, two symmetries strictly protect its mass:
\begin{enumerate}
    \item Because $\Phi$ is an $SO(N)$ singlet, it receives zero one-loop gauge mass shift.
    \item Because $\Phi\sim (-,-)$ vanishes at $y=0,\pi R/2$, no brane-localized mass counterterm $\delta(y)\Phi^{2}$ is allowed by orbifold parity; only the derivative operator $\delta(y)(\partial_{5}\Phi)^{2}$ (renormalized by $\Psi\in\mathbf{N}$ loops) and finite bulk Casimir shifts $\propto N\alpha_{y}\zeta(3)/(4\pi^{3})$ enter, alongside any small shift-symmetry-breaking bulk mass $m_{5,\Phi}^{2}\ll 1/R^{2}$ which shifts $m_{\Phi^{(2)}} \simeq \frac{2}{R} + \frac{1}{4} m_{5,\Phi}^{2} R$.
\end{enumerate}

Defining the mass splitting $\dM \equiv m_{\Phi^{(2)}} - 2m_{\chi}$ (and the dimensionless ratios $\hat{\delta}\equiv \dM/\mchi$ and $\delta_{\mathrm{BW}}\equiv (2\mchi/\mphi)^{2}-1 \simeq -\dM/\mchi$), we obtain two natural theoretical regimes:
\begin{itemize}
    \item Pure one-loop gauge-dominated limit ($\al \gg \alpha_{y}$, $m_{5,\Phi}=0$): The gauge loop pushes $2\mchi$ upward while $m_{\Phi^{(2)}}$ stays fixed, automatically predicting $\dM < 0$ ($\delta_{\mathrm{BW}} > 0$):
    \be
    \frac{\dM}{2\mchi} \simeq -\frac{9(N-1)T_{F}}{32\pi}\,\al\,\ln\!\left(\frac{\Lambda^{2}}{\mu^{2}}\right)\,.
    \label{eq:dM_1loop}
    \ee
    For $N=4$, $T_{F}=1$, $\ln(\Lambda^{2}/\mu^{2})\sim 5$, and $\al \sim 10^{-4}$--$10^{-3}$, Eq.~\eqref{eq:dM_1loop} yields $|\dM|/(2\mchi) \sim 10^{-4}$--$10^{-3}$ (and $\sim 10^{-5}$ for smaller $\al$), naturally realizing the neutrinophilic regime of Ref.~\cite{Abdughani2025PRD} with zero extra bulk mass parameters.
    \item Shift-breaking / Yukawa regime ($m_{5,\Phi}^{2}>0$ or $\alpha_{y}$-dominated): Positive splitting $\dM > 0$ is naturally obtained, producing a finite-velocity resonance peak $v_{\mathrm{peak}} = \sqrt{\dM/\mchi}$ that enables visible SM portals to peak during freeze-out or Galactic halo velocities while saturating below the Planck CMB bound~\cite{Beneke2023}.
\end{itemize}

\subsection{Partial and Total Decay Widths of \texorpdfstring{$\Phi^{(2)}$}{Phi(2)} and \texorpdfstring{$A_{\mu}^{a(0)}$}{A(0)}}

\subsubsection{Dark-Sector Channels}

When $\dM > 0$, $\Phi^{(2)}$ decays at tree level into a DM pair via Eq.~\eqref{eq:L_Phi_chichi}. Summing over spins and all $N$ fundamental colors yields an unsuppressed $s$-wave phase-space scaling ($\propto\beta_{\chi}$):
\be
\Gamma\!\left(\Phi^{(2)} \to \chi\bar{\chi}\right) = \frac{N y_{4}^{2}}{16\pi}\,\mphi\sqrt{1 - \frac{4\mchi^{2}}{\mphi^{2}}}\,\theta(\dM)
\simeq \frac{N y_{4}^{2}}{16\pi}\sqrt{2\mphi\,\dM}\,\theta(\dM)\,.
\label{eq:Gamma_chichi}
\ee

In addition, the bulk fermion $\chi^{(1)}\in\mathbf{N}$ induces the triangle-anomaly decay $\Phi^{(2)} \to A_{\mu}^{a(0)} A_{\nu}^{a(0)}$ for all $d_{G}=\frac{N(N-1)}{2}$ unbroken/light dark gauge bosons. Evaluating the pseudoscalar loop function $f(\tau)=\arcsin^{2}(1/\sqrt{\tau})$ at threshold $\tau = 4\mchi^{2}/\mphi^{2}\simeq 1$, where $|\tau f(1)|^{2} = \pi^{4}/16$, and summing over all $d_{G}$ generators with $\mathrm{Tr}_{\mathbf{N}}(T^{a}T^{b}) = T_{F}\delta^{ab}$ gives
\be
\Gamma\!\left(\Phi^{(2)} \to A^{(0)} A^{(0)}\right) = \frac{\pi}{512}\,N(N-1)\,T_{F}^{2}\,\al^{2}\,y_{4}^{2}\,\mchi\,.
\label{eq:Gamma_AA}
\ee
Although loop-suppressed by $\al^{2}$, this width carries no $\sqrt{\dM/\mchi}$ threshold suppression and grows as $N(N-1)$. Because $A_{\mu}^{a(0)}$ subsequently decays into $e^{+}e^{-}$ via kinetic mixing, $\Phi^{(2)}\to A^{(0)}A^{(0)}$ injects electromagnetic energy during recombination and must be tracked in the total CMB constraint ($\mathrm{CMB}_{\mathrm{tot}}$).

\subsubsection{All 14 Standard Model Two-Body Final States}

Using the brane-derivative boundary value~\eqref{eq:d5Phi}, we define the effective 4D scale $f_{\Phi}^{-1} \equiv \frac{4}{\sqrt{\pi}\Lambda}(\mchi/\Lambda)^{3/2}$ and parametrize the dimensionless effective coupling of each channel $X$ either as an independent effective coupling $g_{X}$ (or in minimal-flavor-violation Yukawa scaling $g_{f} = c_{f} m_{f}/f_{\Phi}$ and $x_{V} = c_{V} \mphi/f_{\Phi}$):
\begin{align}
\Gamma(\Phi^{(2)}\to \nu\bar{\nu}) &= \frac{g_{\nu}^{2}}{8\pi}\,\mphi\,, \label{eq:G_nunu}\\
\Gamma(\Phi^{(2)}\to f\bar{f}) &= \frac{N_{c}^{f} g_{f}^{2}}{8\pi}\,\mphi\sqrt{1-\frac{4m_{f}^{2}}{\mphi^{2}}}\,, \qquad f\in\{e,\mu,\tau,c,b,t\}\,, \label{eq:G_ff}\\
\Gamma(\Phi^{(2)}\to \gamma\gamma) &= \frac{x_{\gamma\gamma}^{2}}{64\pi}\,\mphi\,, \qquad \Gamma(\Phi^{(2)}\to gg) = \frac{x_{gg}^{2}}{8\pi}\,\mphi\,, \label{eq:G_gam_g}\\
\Gamma(\Phi^{(2)}\to W^{+}W^{-}) &= \frac{x_{WW}^{2}}{32\pi}\,\mphi\left(1-\frac{4m_{W}^{2}}{\mphi^{2}}\right)^{3/2}\,, \quad \Gamma(\Phi^{(2)}\to ZZ) = \frac{x_{ZZ}^{2}}{64\pi}\,\mphi\left(1-\frac{4m_{Z}^{2}}{\mphi^{2}}\right)^{3/2}\,, \label{eq:G_WWZZ}\\
\Gamma(\Phi^{(2)}\to Z\gamma) &= \frac{x_{Z\gamma}^{2}}{32\pi}\,\mphi\left(1-\frac{m_{Z}^{2}}{\mphi^{2}}\right)^{3}\,, \label{eq:G_Zgam}\\
\Gamma(\Phi^{(2)}\to hZ) &= \frac{g_{hZ}^{2}}{16\pi}\,\mphi\,\lambda^{3/2}\!\left(1,\frac{m_{h}^{2}}{\mphi^{2}},\frac{m_{Z}^{2}}{\mphi^{2}}\right)\,, \quad \Gamma(\Phi^{(2)}\to hh) = \frac{g_{hh}^{2}}{32\pi}\,\mphi\sqrt{1-\frac{4m_{h}^{2}}{\mphi^{2}}}\,, \label{eq:G_hZhh}
\end{align}
where $\lambda(1,a,b)=(1-a-b)^{2}-4ab$, $N_{c}^{f}=3$ for quarks and $1$ for leptons, and the total decay width is $\Gamma_{\Phi} = \Gamma_{\Phi\to\chi\bar{\chi}} + \Gamma_{\Phi\to A^{(0)}A^{(0)}} + \sum_{X\in\mathrm{SM}}\Gamma_{\Phi\to X}$.

\subsubsection{Light Mediator \texorpdfstring{$A_{\mu}^{a(0)}$}{A(0)} BBN Lifetime}

Via the brane kinetic mixing~\eqref{eq:kin_mix}, each $A_{\mu}^{a(0)}$ decays to $e^{+}e^{-}$ with width
\be
\Gamma\!\left(A^{(0)}\to e^{+}e^{-}\right) = \frac{\alpha_{\mathrm{em}}\,\epsilon_{\mathrm{eff}}^{2}}{3}\,m_{A}\left(1 + \frac{2m_{e}^{2}}{m_{A}^{2}}\right)\sqrt{1 - \frac{4m_{e}^{2}}{m_{A}^{2}}}\,.
\label{eq:Gamma_Aee}
\ee
Requiring decay prior to BBN ($\Gamma_{A} > 10^{-25}\,\mathrm{GeV}$)~\cite{Jedamzik2006,Kawasaki2018} sets the mild lower floor
\be
\epsilon_{\mathrm{eff}} \gtrsim 2.0\times 10^{-11}\sqrt{\frac{100\,\mathrm{MeV}}{m_{A}}}\,,
\label{eq:eps_BBN}
\ee
leaving a wide viable window below current spin-independent direct-detection limits from LZ, XENONnT, and PandaX-4T~\cite{LZ2023,XENONnT2023,PandaX4T2025,LZ2025}.

\section{Factorized Non-Abelian SREF, Unitarity, and Coupled Boltzmann Equations}
\label{sec:sref_cbe}

\subsection{Wilson-Line Factorization and Exact Partial-Wave Unitarity}

By the PNRDM + HSET Wilson-line theorem of Ref.~\cite{Beneke2023}, redefining $\chi_{w}(x)\to Y_{w}(x_{0})\chi_{w}(x)$ with the time-like $SO(N)$ Wilson line $Y_{w}(x) = \mathcal{P}\exp\!\left(i g_{4}\int_{-\infty}^{0} ds\, w\cdot A_{s}^{a}(x+sw) T^{a}\right)$ removes all soft gauge interactions from the DM kinetic term, while the $SO(N)$-singlet resonance $\Phi^{(2)}$ is gauge-neutral and needs no Wilson line. Because the production vertex $\bar{\chi}_{i}^{(1)}\gamma_{5}\chi_{i}^{(1)}\Phi^{(2)}$ is $SO(N)$-invariant, $Y_{w}^{\dagger}Y_{w}=\mathbf{1}_{N}$ cancels identically, proving exact leading-power factorization of the Sommerfeld and Breit--Wigner enhancements for arbitrary $N$.

Averaging over the $4N^{2}$ initial spin and $SO(N)$ states of $\chi_{i}^{(1)}\bar{\chi}_{j}^{(1)}$ (where only the unique $^{1}S_{0}$ spin-singlet and $\mathbf{1}$ group-singlet state couples to $\Phi^{(2)}$), the super-resonant annihilation cross section into any final state $X$ is
\be
\sigma v_{\mathrm{rel}}\!\left(\chi\bar{\chi}\to\Phi^{(2)}\to X\right) = \frac{y_{4}^{2}}{8 N \mchi^{2}}\,R_{\Phi\to X}(v)\,\SSF^{(\mathbf{1})}(v)\,, \qquad
R_{\Phi\to X}(v) = \frac{\mchi\,\Gamma_{\Phi\to X}/2}{\left(\mchi v^{2} - \dM\right)^{2} + \Gamma_{\Phi}^{2}/4}\,,
\label{eq:sv_SR}
\ee
where $v = v_{\mathrm{rel}}/2$ is the center-of-mass velocity of each DM particle, and the singlet $s$-wave Hulth\'en Sommerfeld factor~\cite{Cassel2010,Feng2010,Slatyer2010} is
\be
\SSF^{(\mathbf{1})}(v) = \frac{\pi \alOne}{v}\,
\frac{\sinh\!\left(\frac{12\mchi v}{\pi m_{A}}\right)}{\cosh\!\left(\frac{12\mchi v}{\pi m_{A}}\right) - \cos\!\left(2\pi\sqrt{\frac{6\alOne\mchi}{\pi^{2} m_{A}} - \frac{36\mchi^{2}v^{2}}{\pi^{4} m_{A}^{2}}}\right)}\,.
\label{eq:SSF1}
\ee

Exact partial-wave unitarity check: Setting $\SSF^{(\mathbf{1})}=1$ and substituting $y_{4}^{2} = \frac{8\pi\Gamma_{\Phi\to\chi\bar{\chi}}}{N\mchi v}$ on resonance ($\mchi v^{2} = \dM$) into Eq.~\eqref{eq:sv_SR} yields
\be
\sigma v_{\mathrm{rel}}\Big|_{\mathrm{no\;SF}}
\le \frac{2\pi}{N^{2}\mchi^{2} v}\,\frac{\Gamma_{\Phi\to\chi\bar{\chi}}\,\Gamma_{\Phi\to X}}{\left(\Gamma_{\Phi\to\chi\bar{\chi}}+\Gamma_{\Phi\to X}\right)^{2}}
\le \frac{\pi}{N^{2}\mchi^{2} v_{\mathrm{rel}}}\,.
\label{eq:unitarity_check}
\ee
This matches the exact $J=0$, $SO(N)$-singlet partial-wave unitarity bound~\cite{GriestKamionkowski1990} $\frac{1}{4N^{2}}\frac{4\pi}{\mchi^{2}v_{\mathrm{rel}}}$ with zero discrepancy, confirming all spin and color normalization factors.

Similarly, following Ref.~\cite{TangAbdughani2026JHEP} with spin-color symmetry factor $w = \frac{1}{4N^{2}}$, the factorized DM self-scattering viscosity cross section mediated by $\Phi^{(2)}$ is
\be
\sigma_{\mathrm{SI}}(v) = \frac{2\pi}{N^{2}\mchi\dM}\,\frac{\Gamma_{\Phi\to\chi\bar{\chi}}^{2}/4}{\left(\mchi v^{2} - \dM\right)^{2} + \Gamma_{\Phi}^{2}/4}\,\left[\SSF^{(\mathbf{1})}(v)\right]^{2}\,.
\label{eq:sigma_SI}
\ee
Near a Sommerfeld resonance, $[\SSF^{(\mathbf{1})}]^{2}\propto \alOne^{4} \propto (N-1)^{4}\al^{4}$, overcoming the $1/N^{2}$ color-averaging factor for a net $(N-1)^{4}/N^{2}$ boost at fixed perturbative $\al$.

\subsection{Non-Resonant \texorpdfstring{$\chi\bar{\chi}\to A^{(0)}A^{(0)}$}{chi chibar -> A(0)A(0)} and the \texorpdfstring{$\sqrt{N-1}$}{sqrt(N-1)} Relic-Ceiling Breakthrough}

In any gauged non-Abelian model, DM pairs also annihilate directly into pairs of light gauge bosons $A_{\mu}^{a(0)}A_{\nu}^{b(0)}$. In the $s$-wave ($^{1}S_{0}$) limit, the two-boson state is symmetric in $(a,b)$ and proportional to the anticommutator $\{T^{a},T^{b}\}_{ji}$, which decomposes strictly into the attractive singlet $\mathbf{1}$ and the repulsive symmetric traceless channel $\mathbf{S}$ (zero projection onto $\mathbf{A}$). Evaluating the exact $SO(N)$ traces gives
\be
\sigma v_{\mathrm{rel}}\!\left(\chi\bar{\chi}\to A^{(0)}A^{(0)}\right) = \frac{\pi \al^{2} T_{F}^{2}}{\mchi^{2}}\left[\frac{N-1}{2N^{2}}\,\SSF^{(\mathbf{1})}(v) + \frac{(N-1)(N^{2}-4)}{8N^{2}}\,\SSF^{(\mathbf{S})}(v)\right]\,,
\label{eq:sv_AA}
\ee
where the repulsive symmetric factor $\SSF^{(\mathbf{S})}(v) < 1$ is exponentially suppressed at low velocity ($v \ll |\alSym|$).

Demanding that $\chi\bar{\chi}\to A^{(0)}A^{(0)}$ alone does not over-deplete the thermal relic abundance ($\sigma v_{\mathrm{rel}} \lesssim 2.2\times 10^{-26}\,\mathrm{cm}^{3}\,\mathrm{s}^{-1}$ at freeze-out) sets an analytic upper ceiling on $\al$:
\be
\alpha_{4}^{\max}(\mchi, N) \simeq \frac{0.069}{T_{F}\sqrt{N-1}}\left(\frac{\mchi}{\mathrm{TeV}}\right)\,.
\label{eq:alpha4_max}
\ee
Crucially, substituting Eq.~\eqref{eq:alpha4_max} into the singlet Sommerfeld coupling $\alOne = \frac{N-1}{2}T_{F}\al$ reveals a non-Abelian ceiling breakthrough:
\be
\alpha_{\mathbf{1}}^{\max}(\mchi, N) = \frac{N-1}{2}\,T_{F}\,\alpha_{4}^{\max}(\mchi, N) \simeq 0.035\sqrt{N-1}\left(\frac{\mchi}{\mathrm{TeV}}\right)\,.
\label{eq:alpha1_max}
\ee
Even after enforcing the thermal relic ceiling on $\chi\bar{\chi}\to A^{(0)}A^{(0)}$, the maximum achievable singlet Sommerfeld coupling grows monotonically as $\sqrt{N-1}$, overcoming the Abelian $\alpha_{A}$ bottleneck noted in Ref.~\cite{TangAbdughani2026JHEP}.

\subsection{General-\texorpdfstring{$N$}{N} Coupled Boltzmann Equations and Early Kinetic Decoupling}

With internal degrees of freedom $g_{\chi} = 2N$ per particle ($\chi$ or $\bar{\chi}$) and total Dirac DM yield $Y_{\mathrm{tot}} = 2 Y$, the coupled Boltzmann equations (cBEs) for the comoving number density $Y = n_{\chi}/s$ and dimensionless DM temperature $y = \mchi T_{\chi}/s^{2/3}$ as functions of $x = \mchi/T$ read~\cite{BringmannHofmann2007,Bringmann2009,Gondolo2012,Binder2017,AlaMattinen2020,Binder2021DRAKE,Abdughani2025PRD}:
\begin{align}
\frac{Y'}{Y} &= \frac{s Y}{x \tilde{H}}\left[\frac{Y_{\mathrm{eq}}^{2}}{Y^{2}}\sv_{T} - \sv_{T_{\chi}}\right]\,, \label{eq:cBE_Y}\\
\frac{y'}{y} &= \frac{1}{x \tilde{H}}\langle C_{\mathrm{el}}\rangle_{2}
+ \frac{s Y}{x \tilde{H}}\left[\sv_{T_{\chi}} - \sv_{2,T_{\chi}}\right]
+ \frac{s Y}{x \tilde{H}}\frac{Y_{\mathrm{eq}}^{2}}{Y^{2}}\left[\frac{y_{\mathrm{eq}}}{y}\sv_{2,T} - \sv_{T}\right]
+ 2(1-w)\frac{H}{x\tilde{H}}\,, \label{eq:cBE_y}
\end{align}
where $\tilde{H} \equiv H/(1 + \tilde{g}(T))$ with $\tilde{g}(T) = \frac{T}{3 h_{\mathrm{eff}}}\frac{dh_{\mathrm{eff}}}{dT}$, and the Fokker--Planck elastic collision term is $\langle C_{\mathrm{el}}\rangle_{2} \simeq 2\gamma(T)[y_{\mathrm{eq}}/y - 1]$.

The momentum-transfer rate $\gamma(T)$ receives two distinct microscopic contributions in our 5D $SO(N)$ model:
\begin{enumerate}
    \item $t$-channel pseudoscalar $\Phi^{(2)}$ exchange with neutrinos: Because $\Phi^{(2)}$ is a pseudoscalar, $|\mathcal{M}|^{2}_{\chi\nu\leftrightarrow\chi\nu} \propto 4N(y_{4} g_{\nu})^{2}\,t^{2}/(t-\mphi^{2})^{2}$ is doubly suppressed by momentum transfer ($t^{2}$) compared to vector exchange ($\propto \mchi^{2}\omega^{2}/m_{V}^{4}$ in Ref.~\cite{Abdughani2025PRD}). This triggers even earlier kinetic decoupling, amplifying late-time re-annihilation.
    \item $t$-channel vector $A_{\mu}^{a(0)}$ exchange via kinetic mixing $\epsilon_{\mathrm{eff}}$: Scattering off all relativistic charged SM fermions ($e, \mu, \tau$, and quarks above $T_{\mathrm{QCD}}\simeq 150\,\mathrm{MeV}$) gives $|\mathcal{M}|^{2}_{\chi f\leftrightarrow\chi f} \propto 16N C_{2}(\mathbf{N})(\epsilon_{\mathrm{eff}} e Q_{f} g_{4})^{2}\,[8\mchi^{2}\omega^{2} + 4\mchi^{2}(\omega/\mchi + 1/2)t + t^{2}]/(t-m_{A}^{2})^{2}$, which we integrate analytically over $t \in [-4k_{\mathrm{cm}}^{2}, 0]$ using cancellation-free series/log formulas before performing the thermal momentum integral over $k$.
\end{enumerate}

After kinetic decoupling ($x > x_{\mathrm{kd}}$), DM cools adiabatically as $T_{\chi}\propto a^{-2}$ so that $x_{\mathrm{DM}} \equiv \mchi/T_{\chi} \propto x^{2}/x_{\mathrm{kd}}$. On an exact zero-energy Sommerfeld pole ($\SSF^{(\mathbf{1})}\propto 1/v^{2}\propto x_{\mathrm{DM}}$), the annihilation rate factor satisfies
\be
\frac{s}{x H}\,\sv_{T_{\chi}} \propto x^{-2}\cdot \frac{x^{2}}{x_{\mathrm{kd}}} = \text{const.},
\ee
causing continuous re-annihilation all the way until either Sommerfeld saturation (governed by the detuning $\Delta_{\mathrm{SF}} \equiv m_{A}/m_{A}^{\mathrm{res}} - 1$) or matter--radiation equality ($x_{\mathrm{MRE}} = \mchi / T_{\mathrm{eq}}$ with $T_{\mathrm{eq}} \simeq 0.8\,\mathrm{eV}$).

\section{Standard Model Portals and Observational Constraints}
\label{sec:portals}

A central goal of this study is to map all phenomenologically viable SM final states of the 5D $SO(N)$ model. Table~\ref{tab:portals} classifies the four main portal families (covering all 14 two-body SM decay modes in Eqs.~\eqref{eq:G_nunu}--\eqref{eq:G_hZhh}) together with their dominant astrophysical and laboratory probes.

\begin{table}[htbp]
\centering
\caption{Summary of the detectable Standard Model portal families in the 5D gauged $SO(N)$ SRDM model for general $N$, showing the preferred $\dM$ regime, primary experimental signals, and leading cosmological and laboratory constraints.}
\label{tab:portals}
\footnotesize
\setlength{\tabcolsep}{5pt}
\renewcommand{\arraystretch}{1.28}
\resizebox{\textwidth}{!}{%
\begin{tabular}{@{}l l l l@{}}
\hline\hline
SM Portal Family & $\dM$ Regime & Primary Detectable Signal & Leading Constraints \& $N$-Scaling \\
\hline
\parbox[t]{3.4cm}{\raggedright 1.\ Diphoton / EW ($\gamma\gamma, Z\gamma, W^{+}W^{-}, ZZ$)\strut} & \parbox[t]{2.7cm}{\raggedright $\dM > 0$ ($v_{\mathrm{peak}}\sim 10^{-3}$--$0.15$)\strut} & \parbox[t]{3.6cm}{\raggedright Monochromatic $\gamma$-ray line at $E_{\gamma}=\mchi$ (Fermi-LAT~\cite{FermiLines2015}, H.E.S.S.~\cite{HESSLines2018}, CTA~\cite{CTALines2024})\strut} & \parbox[t]{5.6cm}{\raggedright Total Planck CMB ($\mathrm{CMB}_{\mathrm{tot}}$ incl.\ $A^{(0)}A^{(0)}$) requires detuning $\Delta_{\mathrm{SF}}\neq 0$ for strong Galactic lines; $\Phi^{(2)}$ DD is $q^{4}$-suppressed.\strut} \\[4pt]
\parbox[t]{3.4cm}{\raggedright 2.\ SM Fermions ($b\bar{b}, t\bar{t}, c\bar{c}, \tau^{+}\tau^{-}, \mu^{+}\mu^{-}$)\strut} & \parbox[t]{2.7cm}{\raggedright $\dM \gtrless 0$\strut} & \parbox[t]{3.6cm}{\raggedright Continuum $\gamma$-rays (Fermi-LAT~\cite{FermiDwarf2015,McDaniel2024}, MAGIC~\cite{MAGICFermi2016}, H.E.S.S.~\cite{HESSIGS2022}, CTA~\cite{CTAGC2021}) and $e^{+}/\bar{p}$ (AMS-02~\cite{AMS2021})\strut} & \parbox[t]{5.6cm}{\raggedright Kinetic-mixing $A^{(0)}$ mediates SI DD $\sigma_{\mathrm{SI}}^{\mathrm{DD}}\propto (N-1)\al\epsilon_{\mathrm{eff}}^{2}/m_{A}^{4}$ (LZ~\cite{LZ2025} / XLZD~\cite{XLZD2025}).\strut} \\[4pt]
\parbox[t]{3.4cm}{\raggedright 3.\ Neutrinophilic ($\nu\bar{\nu}$)\strut} & \parbox[t]{2.7cm}{\raggedright $\dM < 0$ (pure one-loop gauge, $m_{5,\Phi}=0$)\strut} & \parbox[t]{3.6cm}{\raggedright Monochromatic $\nu\bar{\nu}$ line (ANTARES~\cite{ANTARES2020}, Super-K~\cite{SuperK2020}, IceCube~\cite{IceCube2023}, KM3NeT~\cite{KM3NeT2025}); CMB-HD ($y_{\nu}$)~\cite{CMBHD2022}\strut} & \parbox[t]{5.6cm}{\raggedright Directly UV-completes Ref.~\cite{Abdughani2025PRD}; EW bremsstrahlung + $A^{(0)}A^{(0)}$ set $\mathrm{CMB}_{\mathrm{tot}}$ ceiling.\strut} \\[4pt]
\parbox[t]{3.4cm}{\raggedright 4.\ Mixed \& All-14-SM ($\nu\bar{\nu}+\gamma\gamma$, full SM)\strut} & \parbox[t]{2.7cm}{\raggedright $\dM \gtrless 0$ (up to $x_{\mathrm{MRE}}$)\strut} & \parbox[t]{3.6cm}{\raggedright Simultaneous multi-messenger $\gamma$, $\nu$, and XLZD direct detection\strut} & \parbox[t]{5.6cm}{\raggedright 13 distinct SM channels can dominate in the Planck band; $A^{(0)}$ BBN floor $\epsilon_{\mathrm{eff}}\gtrsim 2\times 10^{-11}$.\strut} \\
\hline\hline
\end{tabular}%
}
\end{table}

We enforce four simultaneous observational constraints at every scanned parameter point:
\begin{enumerate}
    \item BBN lifetime bound: $\Gamma(A^{(0)}\to e^{+}e^{-}) > 10^{-25}\,\mathrm{GeV}$ (Eq.~\eqref{eq:Gamma_Aee}).
    \item Spin-independent direct detection (LZ): $t$-channel $A_{\mu}^{a(0)}$ exchange induces the DM--nucleon cross section
    \be
    \sigma_{\mathrm{SI}}^{\mathrm{DD}} = \frac{16\pi\,\alpha_{\mathrm{em}}\,\al\,C_{2}(\mathbf{N})\,\epsilon_{\mathrm{eff}}^{2}\,\mu_{\chi p}^{2}}{m_{A}^{4}}\left(\frac{Z}{A}\right)^{2}\,,
    \label{eq:sigma_DD}
    \ee
    evaluated for Xenon ($Z=54, A=131$) against the LZ 90\% CL upper limit~\cite{LZ2023,LZ2025} ($\sigma_{\mathrm{LZ}}\simeq 1.2\times 10^{-47}(\mchi/100\,\mathrm{GeV})\,\mathrm{cm}^{2}$ for $\mchi\ge 100\,\mathrm{GeV}$, comparable to XENONnT~\cite{XENONnT2023} and PandaX-4T~\cite{PandaX4T2025}).
    \item Total Planck CMB energy injection ($\mathrm{CMB}_{\mathrm{tot}}$): At recombination ($v_{\mathrm{CMB}} = 10^{-6}$), we require
    \begin{align}
    p_{\mathrm{ann,tot}} &\equiv \frac{f_{\mathrm{eff}}^{\mathrm{SR}}\,\sigma v_{\mathrm{rel}}^{\mathrm{SR,all}}(v_{\mathrm{CMB}}) + 0.60\,\sigma v_{\mathrm{rel}}(\chi\bar{\chi}\to A^{(0)}A^{(0)};\,v_{\mathrm{CMB}})}{\mchi} \nonumber\\
    &< p_{\mathrm{ann}}^{\mathrm{Planck}} = 3.2\times 10^{-28}\,\mathrm{cm}^{3}\,\mathrm{s}^{-1}\,\mathrm{GeV}^{-1}\,,
    \label{eq:CMB_tot}
    \end{align}
    where $p_{\mathrm{ann}}^{\mathrm{Planck}}$ is the Planck 2018 95\% CL upper limit~\cite{Planck2018}, and $f_{\mathrm{eff}}^{\mathrm{SR}}$ is the branching-ratio-weighted efficiency factor~\cite{Slatyer2016I,Slatyer2016II} over all active SM channels (incorporating the $m_{\chi}$-dependent electroweak bremsstrahlung efficiency~\cite{Cirelli2011PPPC} for $\nu\bar{\nu}$ from Ref.~\cite{Abdughani2025PRD}, $f_{\mathrm{eff}}^{\nu\bar{\nu}} = 0, 0.01, 0.05, 0.10$ at $0.1, 1, 10, 100\,\mathrm{TeV}$) plus the anomaly decay $\Phi^{(2)}\to A^{(0)}A^{(0)}\to 2(e^{+}e^{-})$ ($f_{\mathrm{eff}}^{AA}\simeq 0.60$). Including $\chi\bar{\chi}\to A^{(0)}A^{(0)}$ in $p_{\mathrm{ann,tot}}$ is essential in any UV-complete gauged model and proves much more stringent than the $\nu\bar{\nu}$-only CMB bound on exact Sommerfeld poles.
    \item Galactic $s$-wave partial-wave unitarity: At $v_{\mathrm{Gal}}=10^{-3}$ ($v_{\mathrm{rel}}=2\times 10^{-3}$), we enforce the partial-wave unitarity bound $\sigma v_{\mathrm{rel,tot}}(v_{\mathrm{Gal}}) < \pi / (\mchi^{2} v_{\mathrm{rel}})$~\cite{GriestKamionkowski1990}.
\end{enumerate}

\section{Numerical Scan Results Across Six Standard Model Portals}
\label{sec:numerical}

\subsection{Numerical Methodology and Scan Design}

To explore the high-dimensional general-$N$ parameter space reliably up to $x_{\max} = 10^{10}$--$10^{13}$, we use a standalone Python implementation of the \texttt{DRAKE v1.0}~\cite{Binder2021DRAKE} coupled Boltzmann framework incorporating the exact QCD equation-of-state background plasma table \texttt{dof\_Drees\_etal.dat}~\cite{Drees2015}, relativistic thermal averages $\sv_{T}$ and $\sv_{2,T}$, adaptive log-log tabulation, and implicit trapezoidal/Euler Newton cBE solvers. Against the three official precomputed \texttt{DRAKE v1.0} benchmarks, our solver reproduces $\Oh_{\mathrm{nBE}}$ and $\Oh_{\mathrm{cBE}}$ to sub-percent precision: $+0.005\%$ (\texttt{WIMP}), $-0.039\%$ (\texttt{SE}), and $+0.66\%$ (\texttt{VRES}). Furthermore, to prevent double-precision cancellation at ultra-large $x_{\mathrm{DM}}\sim 10^{18}$--$10^{25}$, we refactored both the Hulth\'en denominator ($\cosh a - \cos b = 2\sinh^{2}(a/2)+2\sin^{2}(b/2)$) and the asymptotic thermal-average polynomials analytically in terms of $u = \sqrt{s/(4\mchi^{2})-1}$ and $d = u^{2}/(\sqrt{1+u^{2}}+1)$.

We executed six large-scale Latin Hypercube scans totaling $105{,}000$ parameter points across $SO(3)$, $SO(4)$, and $SO(6)$ over $\mchi\in[50, 10^{4}]\,\mathrm{GeV}$, $\al\in[10^{-4}, 0.15]$, $y_{4}\in[10^{-4}, 0.5]$, $|\dM|/\mchi\in[10^{-7}, 10^{-1}]$, and $\epsilon_{\mathrm{eff}}\in[10^{-11}, 10^{-8}]$:
\begin{enumerate}
    \item Pure $\nu\bar{\nu}$ ($15{,}000$ pts, $x_{\max}=10^{10}$, exact $n=1,2$ Sommerfeld poles $\Delta_{\mathrm{SF}}=0$, $\dM < 0$);
    \item Pure $\gamma\gamma$ ($15{,}000$ pts, $x_{\max}=10^{10}$, mixed exact/detuned/ratio $m_{A}$, $\dM > 0$, with velocity-averaged dwarf and cluster SIDM computed for every point);
    \item Pure $b\bar{b}$ ($15{,}000$ pts, $x_{\max}=10^{10}$, mixed $m_{A}$, $\dM \gtrless 0$);
    \item Pure $W^{+}W^{-}$ ($15{,}000$ pts, $x_{\max}=10^{10}$, mixed $m_{A}$, $\dM \gtrless 0$);
    \item Mixed $\nu\bar{\nu}+\gamma\gamma$ ($15{,}000$ pts, $x_{\max}=10^{10}$, fixed coupling weight ratio $g_{\gamma\gamma}/g_{\nu}=10^{-3}$, detuned/exact poles);
    \item All 14 SM Channels ($30{,}000$ pts, all 14 two-body SM final states active with independent couplings, integrated up to matter--radiation equality $x_{\max}=x_{\mathrm{MRE}}\in[6.25\times 10^{10}, 10^{13}]$).
\end{enumerate}

All $105{,}000$ points converged in the coupled Boltzmann solver, with $104{,}998/105{,}000$ ($99.998\%$) achieving simultaneous finite nBE and cBE convergence (the two excluded points lack finite nBE output, lie far below the Planck band with $\Oh_{\mathrm{cBE,tot}} \le 2\times 10^{-5}$, and fail $\mathrm{CMB}_{\mathrm{tot}}$). Table~\ref{tab:scan_summary} summarizes the yields, constraint survival rates, and suppression ratios across all six datasets.

\begin{table}[htbp]
\centering
\caption{Global summary of our $105{,}000$-point Latin Hypercube scans ($104{,}998$ simultaneously converged in both nBE and cBE) across $SO(3)$, $SO(4)$, and $SO(6)$ for six SM portal configurations. Viable Planck-band points satisfy $0.10 \le \Oh_{\mathrm{cBE,tot}} \le 0.14$ and pass BBN, LZ direct detection, total Planck CMB ($\mathrm{CMB}_{\mathrm{tot}}$), and Galactic partial-wave unitarity.}
\label{tab:scan_summary}
\footnotesize
\setlength{\tabcolsep}{4pt}
\renewcommand{\arraystretch}{1.18}
\resizebox{\textwidth}{!}{%
\begin{tabular}{@{}l c c c c c c c@{}}
\hline\hline
Scan Dataset & Pts & $x_{\max}$ & Pass All ($\mathrm{CMB}_{\mathrm{tot}}$) & Viable Planck & $\min(\mathrm{cBE/nBE})$ & Med.\ $\mathrm{cBE/nBE}$ & Viable $\mchi$ [GeV] \\
\hline
Pure $\nu\bar{\nu}$ & $15{,}000$ & $10^{10}$ & $1{,}389$ ($9.3\%$) & $21$ & $2.35\times 10^{-9}$ & $1.17\times 10^{-7}$ & $1978$--$9856$ \\
Pure $\gamma\gamma$ & $15{,}000$ & $10^{10}$ & $3{,}652$ ($24.3\%$) & $63$ & $4.15\times 10^{-9}$ & $1.12\times 10^{-2}$ & $63.3$--$9628$ \\
Pure $b\bar{b}$ & $15{,}000$ & $10^{10}$ & $3{,}212$ ($21.4\%$) & $30$ & $6.98\times 10^{-10}$ & $4.54\times 10^{-3}$ & $57.4$--$9859$ \\
Pure $W^{+}W^{-}$ & $15{,}000$ & $10^{10}$ & $3{,}375$ ($22.5\%$) & $32$ & $6.98\times 10^{-10}$ & $4.89\times 10^{-3}$ & $104$--$9252$ \\
Mixed $\nu\bar{\nu}+\gamma\gamma$ & $15{,}000$ & $10^{10}$ & $1{,}344$ ($9.0\%$) & $31$ & $5.06\times 10^{-10}$ & $4.73\times 10^{-5}$ & $1004$--$8656$ \\
All 14 SM & $30{,}000$ & $x_{\mathrm{MRE}}$ & $5{,}118$ ($17.1\%$) & $89$ & $1.03\times 10^{-10}$ & $4.25\times 10^{-3}$ & $76.3$--$9436$ \\
\hline
\textbf{Combined Total} & $\mathbf{105{,}000}$ & $10^{10}$--$10^{13}$ & $\mathbf{18{,}090}$ & $\mathbf{266}$ & $\mathbf{1.03\times 10^{-10}}$ & --- & $\mathbf{57.4}$--$\mathbf{9859}$ \\
\hline\hline
\end{tabular}%
}
\end{table}

\subsection{Early Kinetic Decoupling and the Two Viable Regimes}

\begin{figure}[htbp]
\centering
\includegraphics[width=0.98\textwidth]{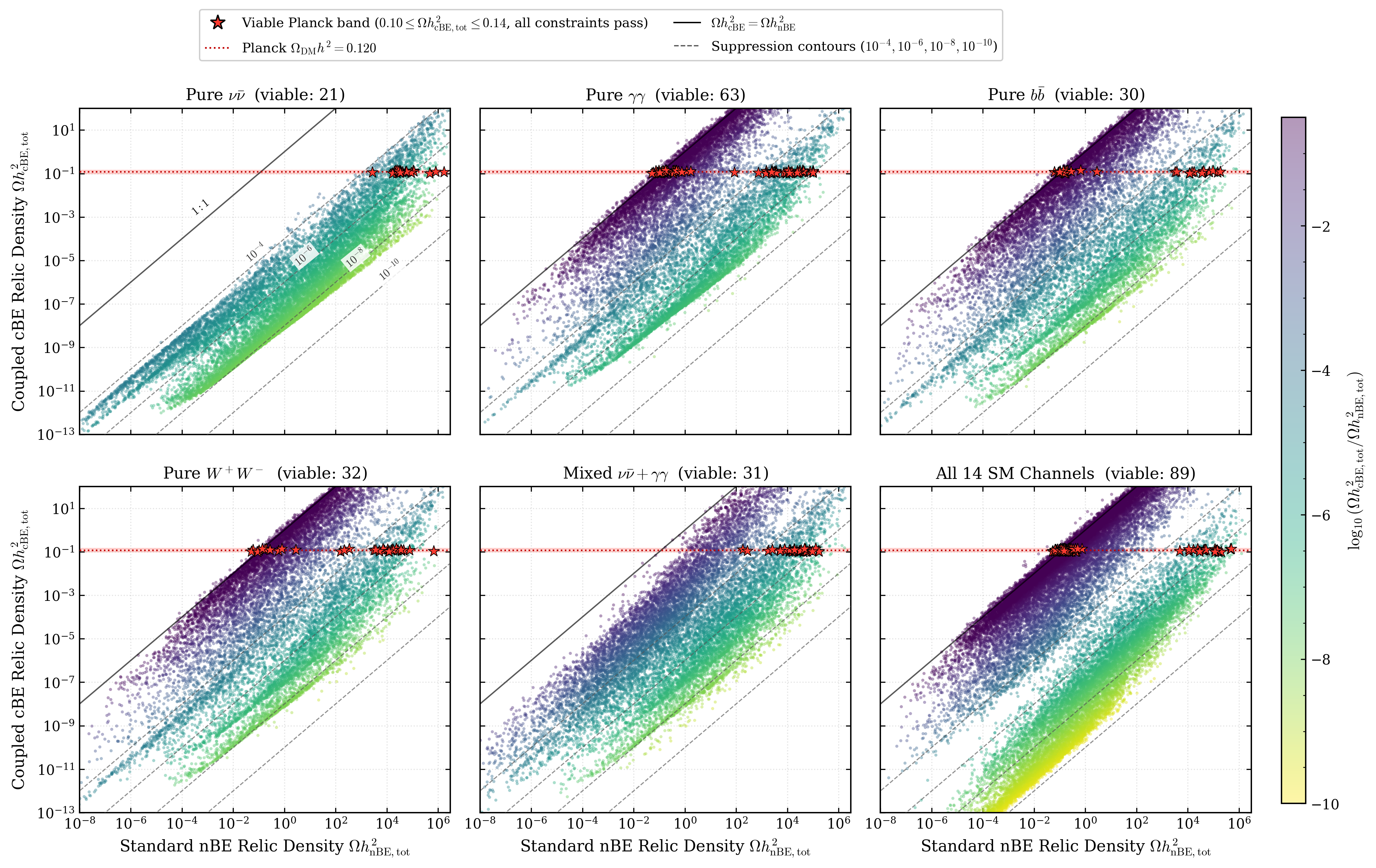}
\caption{Coupled Boltzmann relic density $\Oh_{\mathrm{cBE,tot}}$ versus standard number-density prediction $\Oh_{\mathrm{nBE,tot}}$ across all six SM portal scans ($104{,}998$ converged points out of $105{,}000$), colored by $\log_{10}(\Oh_{\mathrm{cBE,tot}}/\Oh_{\mathrm{nBE,tot}})$. Red stars denote the $266$ viable Planck-band points ($0.10\le \Oh_{\mathrm{cBE,tot}}\le 0.14$) satisfying BBN, LZ direct detection, total Planck CMB ($\mathrm{CMB}_{\mathrm{tot}}$), and unitarity bounds. Diagonal dashed lines mark $10^{-4}$, $10^{-6}$, $10^{-8}$, and $10^{-10}$ suppression contours.}
\label{fig:cBE_nBE}
\end{figure}

Figure~\ref{fig:cBE_nBE} shows the coupled cBE relic density $\Oh_{\mathrm{cBE,tot}}$ versus the standard nBE prediction $\Oh_{\mathrm{nBE,tot}}$ across all six scans. Continuous post-kinetic-decoupling re-annihilation drives extreme suppression---reaching $\Oh_{\mathrm{cBE}}/\Oh_{\mathrm{nBE}} = 2.35\times 10^{-9}$ in the pure $\nu\bar{\nu}$ scan ($5.06\times 10^{-10}$ in the mixed $\nu\bar{\nu}+\gamma\gamma$ scan) at $x_{\max}=10^{10}$, and $1.03\times 10^{-10}$ at $x_{\max}=x_{\mathrm{MRE}}$ in the All-14-SM scan. Across all six portals, $266$ points land inside the tighter viable Planck band ($0.10\le \Oh_{\mathrm{cBE,tot}}\le 0.14$) while satisfying every cosmological and laboratory bound.

\begin{figure}[htbp]
\centering
\includegraphics[width=0.98\textwidth]{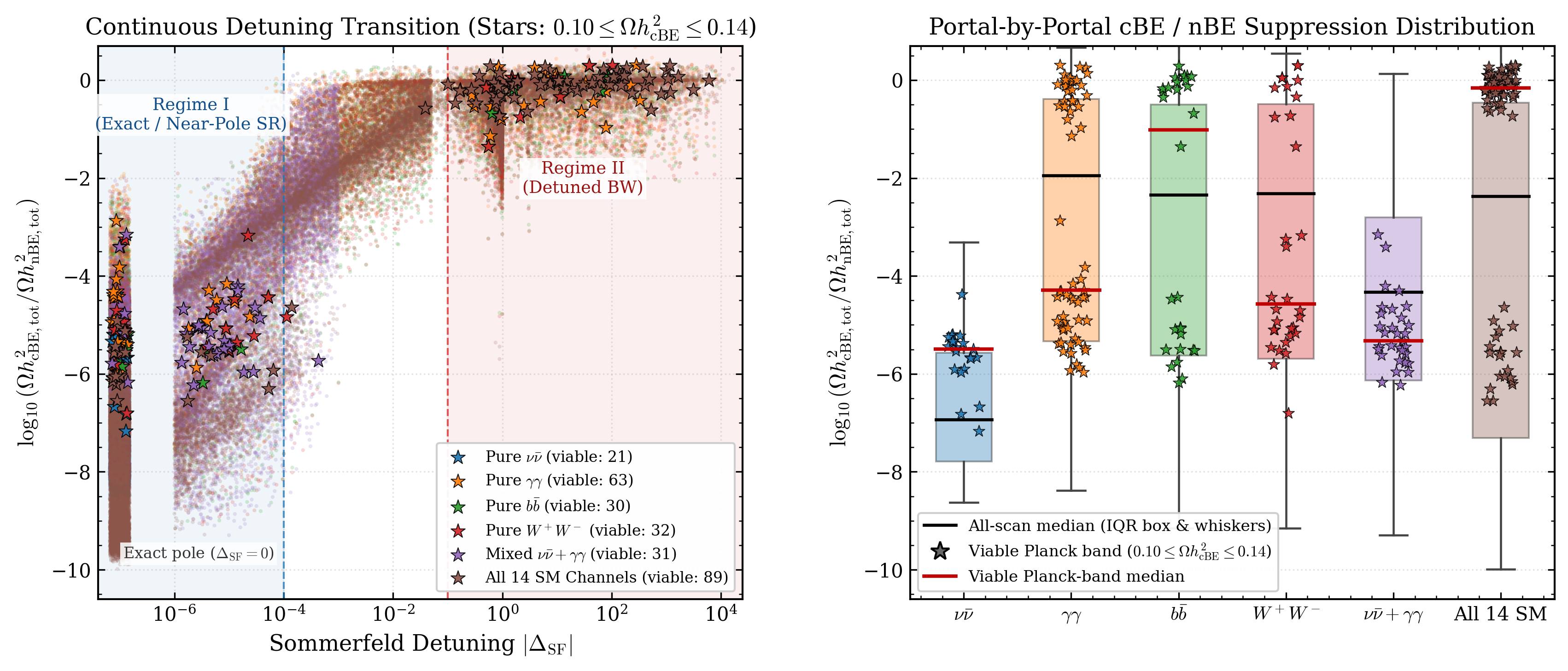}
\caption{Left: Relic suppression ratio $\log_{10}(\Oh_{\mathrm{cBE,tot}}/\Oh_{\mathrm{nBE,tot}})$ as a function of Sommerfeld detuning $|\Delta_{\mathrm{SF}}| = |m_{A}/m_{A}^{\mathrm{res}}-1|$ across all six portals (exact-pole points with $\Delta_{\mathrm{SF}}=0$ are displayed in the vertical strip near $10^{-7}$), highlighting the $266$ viable Planck-band points (stars) and the separation between Regime~I (exact/near-pole super-resonance) and Regime~II (detuned, Breit--Wigner-dominated). Right: Portal-by-portal distribution of $\log_{10}(\Oh_{\mathrm{cBE,tot}}/\Oh_{\mathrm{nBE,tot}})$ comparing all converged scan points (interquartile boxes and whiskers, black medians) against viable Planck-band points (overlaid stars and red medians).}
\label{fig:detuning}
\end{figure}

Plotting $\Oh_{\mathrm{cBE,tot}}/\Oh_{\mathrm{nBE,tot}}$ directly against the Sommerfeld detuning $|\Delta_{\mathrm{SF}}| = |m_{A}/m_{A}^{\mathrm{res}}-1|$ in Fig.~\ref{fig:detuning} exposes a clean bifurcation of the $266$ viable Planck points into two physical regimes ($140$ in Regime~I, $122$ in Regime~II, and $4$ in the intermediate transition region $10^{-4} < |\Delta_{\mathrm{SF}}| < 10^{-1}$):
\begin{itemize}
    \item \textbf{Regime I (Exact / Near-Pole Super-Resonance, $|\Delta_{\mathrm{SF}}| \lesssim 10^{-4}$):} Post-kinetic-decoupling re-annihilation dominates, reducing $\Oh_{\mathrm{cBE,tot}}/\Oh_{\mathrm{nBE,tot}}$ to $6.8\times 10^{-8}$--$1.3\times 10^{-3}$. Remarkably, even visible portals ($\gamma\gamma$, $b\bar{b}$, $W^{+}W^{-}$, and All-14-SM) support $89$ viable Regime-I points at TeV masses ($\mchi \sim 0.83$--$9.9\,\mathrm{TeV}$) and small gauge couplings ($\al \sim 1.0\times 10^{-4}$--$1.0\times 10^{-3}$), where standard nBE overestimates the relic abundance by $3$--$6$ orders of magnitude ($\Oh_{\mathrm{nBE,tot}}\sim 86$--$6.8\times 10^{5}$).
    \item \textbf{Regime II (Detuned / Breit--Wigner-Dominated, $|\Delta_{\mathrm{SF}}| \gtrsim 10^{-1}$):} Finite detuning saturates $\SSF^{(\mathbf{1})}(v)$ above $v_{\mathrm{CMB}}=10^{-6}$, yielding moderate cBE/nBE ratios ($\Oh_{\mathrm{cBE,tot}}/\Oh_{\mathrm{nBE,tot}} \sim 0.04$--$2.0$, including mild enhancements above unity when early kinetic decoupling cools DM below a $\dM > 0$ resonance peak) while allowing $\dM > 0$ to place the Breit--Wigner resonance near Galactic halo velocities without violating Planck CMB limits.
\end{itemize}

\subsection{Viable Parameter Space Across \texorpdfstring{$SO(3)$, $SO(4)$, and $SO(6)$}{SO(3), SO(4), and SO(6)}}

\begin{figure}[htbp]
\centering
\includegraphics[width=0.98\textwidth]{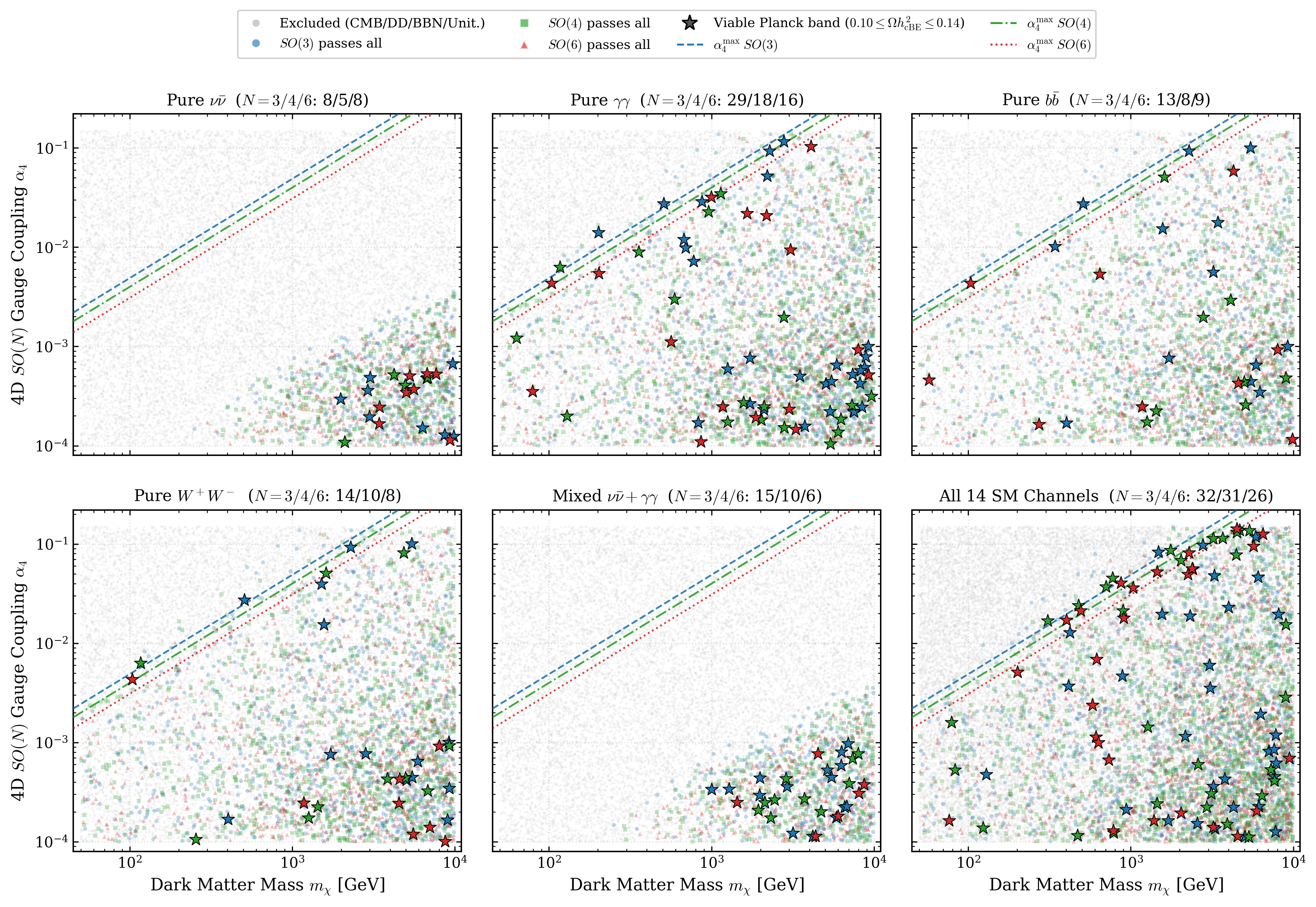}
\caption{Viable parameter space in the $(\mchi,\al)$ plane across all six portal scans. Gray dots are excluded by at least one constraint; colored symbols pass all constraints (including $\mathrm{CMB}_{\mathrm{tot}}$), colored by gauge group rank: $SO(3)$ (blue), $SO(4)$ (green), and $SO(6)$ (red). Stars highlight the $266$ viable Planck-band benchmarks ($0.10\le \Oh_{\mathrm{cBE,tot}}\le 0.14$), and the dashed, dot-dashed, and dotted lines show the analytic $\chi\bar{\chi}\to A^{(0)}A^{(0)}$ ceilings $\alpha_{4}^{\max}(\mchi,N)$ for $SO(3)$, $SO(4)$, and $SO(6)$, respectively.}
\label{fig:param_space}
\end{figure}

Figure~\ref{fig:param_space} maps the $(\mchi, \al)$ plane across all six scans, separating the $266$ viable Planck-band benchmarks by $SO(N)$ group rank ($111$ for $SO(3)$ in blue, $82$ for $SO(4)$ in green, and $73$ for $SO(6)$ in red). Two clear islands appear:
\begin{enumerate}
    \item In the exact-pole scans (Pure $\nu\bar{\nu}$ and Mixed $\nu\bar{\nu}+\gamma\gamma$), the $\mathrm{CMB}_{\mathrm{tot}}$ bound on $\chi\bar{\chi}\to A^{(0)}A^{(0)}\to 2(e^{+}e^{-})$ restricts viable points to $\al \lesssim 10^{-3}$ and heavy TeV masses ($\mchi \in [1.00, 9.86]\,\mathrm{TeV}$).
    \item In the mixed-$m_{A}$ visible scans (Pure $\gamma\gamma$, Pure $b\bar{b}$, Pure $W^{+}W^{-}$, and All-14-SM), detuned Regime-II points open a second viable island running right along the analytic ceilings $\alpha_{4}^{\max}(\mchi, N)$ from $\mchi \approx 57.4\,\mathrm{GeV}$ up to $9.86\,\mathrm{TeV}$.
\end{enumerate}

Table~\ref{tab:benchmarks} lists eight representative viable Planck-band benchmarks from the $105{,}000$-point dataset spanning all six scans, all three gauge groups, and both regimes.

\begin{table}[t]
\centering
\caption{Representative fully viable Planck-band benchmarks (closest to $\Oh_{\mathrm{DM}}=0.120$ and illustrating both Regime~I and Regime~II) across all six portal scans. Every benchmark passes BBN, LZ direct detection, $\mathrm{CMB}_{\mathrm{tot}}$, Galactic partial-wave unitarity, and present-day Dirac-adjusted ($\times 2$) Galactic indirect-detection limits (Einasto halo profile). In particular, the detuned Regime-II diphoton benchmark \texttt{Pure} $\gamma\gamma$ row~13815 is a representative unexcluded realization lying within projected CTA $\gamma\gamma$-line sensitivity.}
\label{tab:benchmarks}
\footnotesize
\setlength{\tabcolsep}{3.5pt}
\renewcommand{\arraystretch}{1.18}
\resizebox{\textwidth}{!}{%
\begin{tabular}{@{}l c c c c c c c c c c@{}}
\hline\hline
Portal (Row) & $SO(N)$ & $\mchi$ [GeV] & $\al$ & $\dM/\mchi$ & $\Delta_{\mathrm{SF}}$ & $\Oh_{\mathrm{nBE,tot}}$ & $\Oh_{\mathrm{cBE,tot}}$ & $\mathrm{cBE/nBE}$ & $\sv_{\mathrm{Gal,SM}}$ [$\mathrm{cm}^{3}/\mathrm{s}$] & Gal.\ ID \\
\hline
Pure $\nu\bar{\nu}$ (8307, Reg.~I) & $SO(4)$ & $4230.8$ & $5.19\times 10^{-4}$ & $-1.50\times 10^{-3}$ & $0$ & $1.93\times 10^{4}$ & $0.1193$ & $6.16\times 10^{-6}$ & $1.25\times 10^{-37}$ & Pass \\
Pure $\gamma\gamma$ (744, Reg.~I) & $SO(3)$ & $7379.6$ & $5.25\times 10^{-4}$ & $+4.01\times 10^{-2}$ & $0$ & $1.01\times 10^{5}$ & $0.1205$ & $1.19\times 10^{-6}$ & $2.56\times 10^{-37}$ & Pass \\
Pure $\gamma\gamma$ (13815, Reg.~II) & $SO(6)$ & $1653.3$ & $2.19\times 10^{-2}$ & $+1.29\times 10^{-3}$ & $+12.6$ & $0.151$ & $0.1232$ & $0.816$ & $8.36\times 10^{-28}$ & Pass (CTA) \\
Pure $b\bar{b}$ (10055, Reg.~I) & $SO(6)$ & $9859.1$ & $1.16\times 10^{-4}$ & $+2.38\times 10^{-7}$ & $+3.0\times 10^{-6}$ & $1.84\times 10^{5}$ & $0.1206$ & $6.55\times 10^{-7}$ & $9.04\times 10^{-32}$ & Pass \\
Pure $b\bar{b}$ (620, Reg.~II) & $SO(3)$ & $1567.1$ & $1.54\times 10^{-2}$ & $+1.62\times 10^{-6}$ & $-0.549$ & $2.80$ & $0.1228$ & $4.38\times 10^{-2}$ & $1.35\times 10^{-27}$ & Pass \\
Pure $W^{+}W^{-}$ (6109, Reg.~II) & $SO(4)$ & $1609.4$ & $5.09\times 10^{-2}$ & $-2.11\times 10^{-4}$ & $+11.4$ & $0.275$ & $0.1252$ & $0.455$ & $5.19\times 10^{-28}$ & Pass \\
Mixed $\nu\bar{\nu}+\gamma\gamma$ (9740) & $SO(4)$ & $7022.3$ & $3.86\times 10^{-4}$ & $+2.85\times 10^{-3}$ & $+3.0\times 10^{-6}$ & $1.22\times 10^{4}$ & $0.1199$ & $9.79\times 10^{-6}$ & $5.12\times 10^{-32}$ & Pass \\
All 14 SM (20957, $x_{\mathrm{MRE}}$) & $SO(6)$ & $4531.5$ & $1.13\times 10^{-4}$ & $+3.95\times 10^{-3}$ & $0$ & $1.42\times 10^{5}$ & $0.1196$ & $8.44\times 10^{-7}$ & $6.77\times 10^{-31}$ & Pass \\
\hline\hline
\end{tabular}%
}
\end{table}

\subsection{Multi-Messenger Indirect and Direct Detection Prospects}

\begin{figure}[htbp]
\centering
\includegraphics[width=0.98\textwidth]{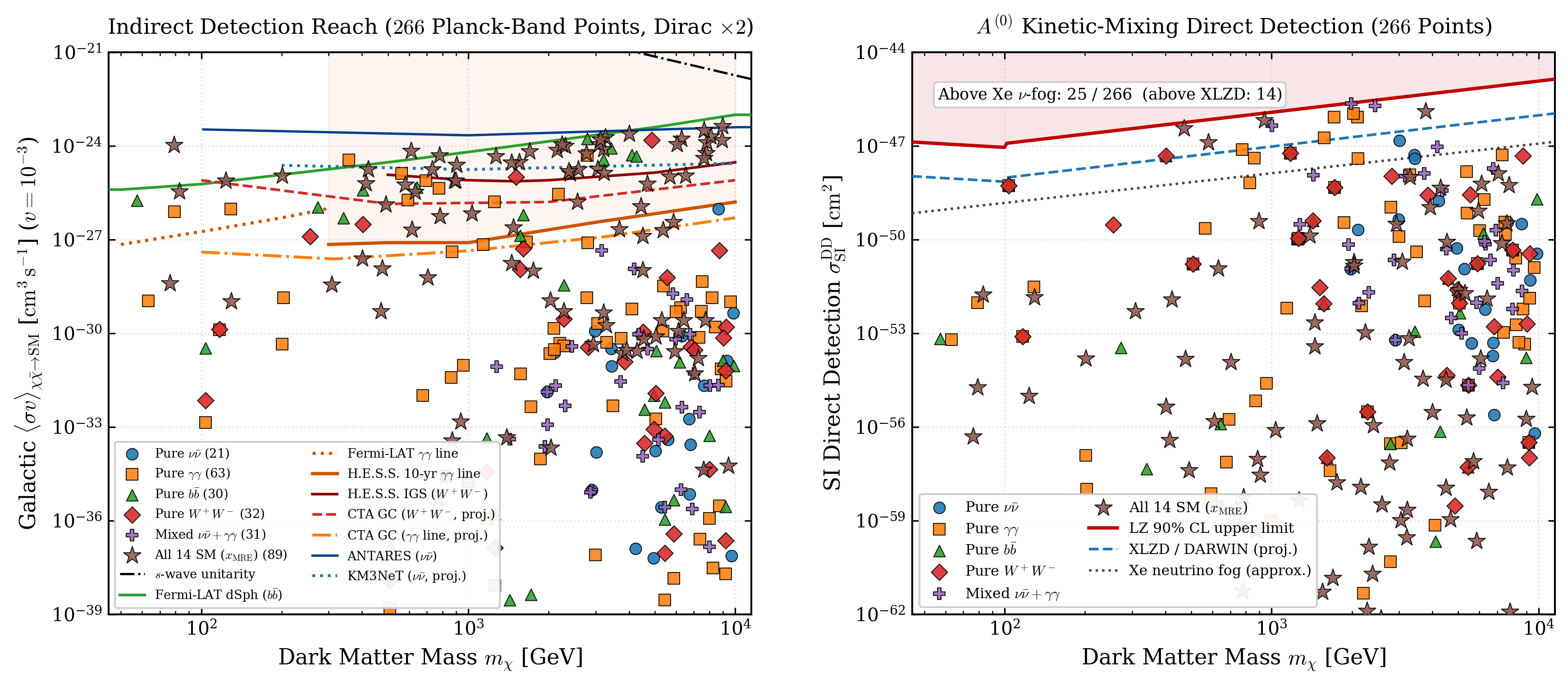}
\caption{Left: Galactic annihilation cross section $\sv_{\chi\bar{\chi}\to\mathrm{SM}}$ at $v=10^{-3}$ versus $\mchi$ for all $266$ Planck-band points ($0.10\le \Oh_{\mathrm{cBE,tot}}\le 0.14$) passing BBN, LZ, $\mathrm{CMB}_{\mathrm{tot}}$, and unitarity, compared against $s$-wave partial-wave unitarity, Dirac-adjusted ($\times 2$, Einasto profile where applicable) ANTARES~\cite{ANTARES2020} and KM3NeT ($\nu\bar{\nu}$)~\cite{KM3NeT2025}, Fermi-LAT dwarf spheroidal ($b\bar{b}$)~\cite{FermiDwarf2015,McDaniel2024} and Pass~8 $\gamma\gamma$-line~\cite{FermiLines2015} bounds, H.E.S.S.\ 10-year $\gamma\gamma$-line (shaded above)~\cite{HESSLines2018} and Inner Galaxy Survey continuum ($W^{+}W^{-}$)~\cite{HESSIGS2022} limits, and projected CTA $\gamma$-ray sensitivities~\cite{CTAGC2021,CTALines2024}. Right: Spin-independent DM--nucleon direct detection cross section $\sigma_{\mathrm{SI}}^{\mathrm{DD}}$ via $A^{(0)}$ kinetic mixing versus $\mchi$, showing the LZ 90\% CL limit~\cite{LZ2023,LZ2025}, XLZD/DARWIN projection~\cite{DARWIN2016,XLZD2025}, and Xenon neutrino fog~\cite{Billard2014,OHare2021} ($25/266$ viable points lie above the neutrino fog).}
\label{fig:indirect_direct}
\end{figure}

Figure~\ref{fig:indirect_direct} displays the indirect and direct detection signatures of all $266$ Planck-band points ($0.10\le \Oh_{\mathrm{cBE,tot}}\le 0.14$) passing BBN, LZ direct detection, $\mathrm{CMB}_{\mathrm{tot}}$, and Galactic partial-wave unitarity. Because $\chi^{(1)}$ is a Dirac fermion, experimental upper limits quoted for self-conjugate (Majorana) dark matter relax by a factor of $2$ in $\sv$; all indirect-detection curves and audits below incorporate this Dirac normalization under a standard Einasto halo profile.

On the indirect-detection front (left panel), present-day Galactic $\gamma$-ray searches provide an important complementary constraint on the detuned Regime-II ($\dM > 0$) branch, where annihilation is suppressed at $v_{\mathrm{CMB}}=10^{-6}$ but enhanced near $v_{\mathrm{Gal}}=10^{-3}$. Auditing the $266$ Planck-band points against Dirac-adjusted limits shows that $10$ of the $63$ \texttt{Pure} $\gamma\gamma$ points are already excluded by $\gamma$-ray line searches ($8$ above $300\,\mathrm{GeV}$ by H.E.S.S.\ 10-year data~\cite{HESSLines2018}, and $2$ below $300\,\mathrm{GeV}$ by Fermi-LAT Pass~8~\cite{FermiLines2015}), while $5$ of the $89$ \texttt{All 14 SM} points have a $\gamma\gamma$-line sub-channel exceeding those line bounds. For continuum channels, $2$ of the $32$ \texttt{Pure} $W^{+}W^{-}$ points (rows~7810 and 3266) are excluded by the Dirac-adjusted H.E.S.S.\ Inner Galaxy Survey limit~\cite{HESSIGS2022}, whereas all $30$ \texttt{Pure} $b\bar{b}$ points pass the Dirac-adjusted Fermi-LAT dwarf spheroidal limit~\cite{FermiDwarf2015,McDaniel2024} (though the $5$ highest-rate multi-TeV $b\bar{b}$ realizations with $\sv_{bb}\sim 3.7\times 10^{-25}$--$1.7\times 10^{-24}\,\mathrm{cm}^{3}\,\mathrm{s}^{-1}$ would be pressured by Galactic Center continuum searches). In particular, the high-$\sv$ examples \texttt{Pure} $\gamma\gamma$ row~10434 ($SO(6)$, $\mchi=563.7\,\mathrm{GeV}$, $\Oh_{\mathrm{cBE,tot}}=0.1359$, $\mathrm{cBE/nBE}=0.293$, $\sv_{\gamma\gamma}=1.32\times 10^{-25}\,\mathrm{cm}^{3}\,\mathrm{s}^{-1}$), \texttt{Pure} $\gamma\gamma$ row~13800 ($SO(6)$, $\mchi=2173.6\,\mathrm{GeV}$, $\Oh_{\mathrm{cBE,tot}}=0.1194$, $\mathrm{cBE/nBE}=0.159$, $\sv_{\gamma\gamma}=2.88\times 10^{-26}\,\mathrm{cm}^{3}\,\mathrm{s}^{-1}$), and \texttt{Pure} $W^{+}W^{-}$ row~3266 ($SO(3)$, $\mchi=1512.6\,\mathrm{GeV}$, $\Oh_{\mathrm{cBE,tot}}=0.1105$, $\mathrm{cBE/nBE}=0.189$, $\sv_{WW}=1.01\times 10^{-25}\,\mathrm{cm}^{3}\,\mathrm{s}^{-1}$) are all excluded by H.E.S.S.

Below current limits, however, $53/63$ \texttt{Pure} $\gamma\gamma$, $30/32$ \texttt{Pure} $W^{+}W^{-}$, and all $31/31$ \texttt{Mixed} $\nu\bar{\nu}+\gamma\gamma$ and $21/21$ \texttt{Pure} $\nu\bar{\nu}$ Planck-band points remain safely viable. Most notably, two unexcluded Regime-II diphoton benchmarks fall directly inside the projected Dirac-adjusted CTA Galactic Center $\gamma\gamma$-line sensitivity~\cite{CTAGC2021,CTALines2024} (alongside complementary reach from joint DAMPE+Fermi-LAT~\cite{DAMPEFermi2023} and MAGIC+Fermi-LAT~\cite{MAGICFermi2016} analyses): \texttt{Pure} $\gamma\gamma$ row~13815 ($SO(6)$, $\mchi=1653.3\,\mathrm{GeV}$, $\Oh_{\mathrm{cBE,tot}}=0.1232$, $\mathrm{cBE/nBE}=0.816$, $\sv_{\gamma\gamma}=8.36\times 10^{-28}\,\mathrm{cm}^{3}\,\mathrm{s}^{-1}$, listed in Table~\ref{tab:benchmarks}) and row~6892 ($SO(4)$, $\mchi=1138.3\,\mathrm{GeV}$, $\Oh_{\mathrm{cBE,tot}}=0.1024$, $\mathrm{cBE/nBE}=0.292$, $\sv_{\gamma\gamma}=6.93\times 10^{-28}\,\mathrm{cm}^{3}\,\mathrm{s}^{-1}$). Unexcluded continuum benchmarks such as \texttt{Pure} $b\bar{b}$ row~620 ($\sv_{bb}=1.35\times 10^{-27}\,\mathrm{cm}^{3}\,\mathrm{s}^{-1}$) and \texttt{Pure} $W^{+}W^{-}$ row~6109 ($\sv_{WW}=5.19\times 10^{-28}\,\mathrm{cm}^{3}\,\mathrm{s}^{-1}$) sit well below current Fermi-LAT and H.E.S.S.\ limits. In contrast, exact-pole Regime-I points typically have strongly suppressed Galactic signals ($\sim 10^{-38}$--$10^{-29}\,\mathrm{cm}^{3}\,\mathrm{s}^{-1}$, with a single multi-TeV neutrinophilic benchmark, row~4505 at $\mchi=8647\,\mathrm{GeV}$, reaching $9.71\times 10^{-27}\,\mathrm{cm}^{3}\,\mathrm{s}^{-1}$, safely below ANTARES~\cite{ANTARES2020} and KM3NeT~\cite{KM3NeT2025}) because the $1/v^{2}$ growth from $v_{\mathrm{Gal}}=10^{-3}$ to $v_{\mathrm{CMB}}=10^{-6}$ imposes a tight CMB cap.

Complementing indirect searches, the right panel of Fig.~\ref{fig:indirect_direct} shows that $A_{\mu}^{a(0)}$ kinetic mixing provides a robust direct-detection probe even for Regime-I points: $25$ of the $266$ viable Planck-band points lie above the Xenon neutrino fog~\cite{Billard2014,OHare2021} and below the LZ bound~\cite{LZ2023,LZ2025} (including $14$ points above the projected XLZD/DARWIN reach), placing them squarely within the discovery window of next-generation liquid-xenon experiments~\cite{DARWIN2016,XLZD2025}.

\subsection{Visible-Portal SIDM Tension and All-14-SM Channel Dominance}

\begin{figure}[htbp]
\centering
\includegraphics[width=0.98\textwidth]{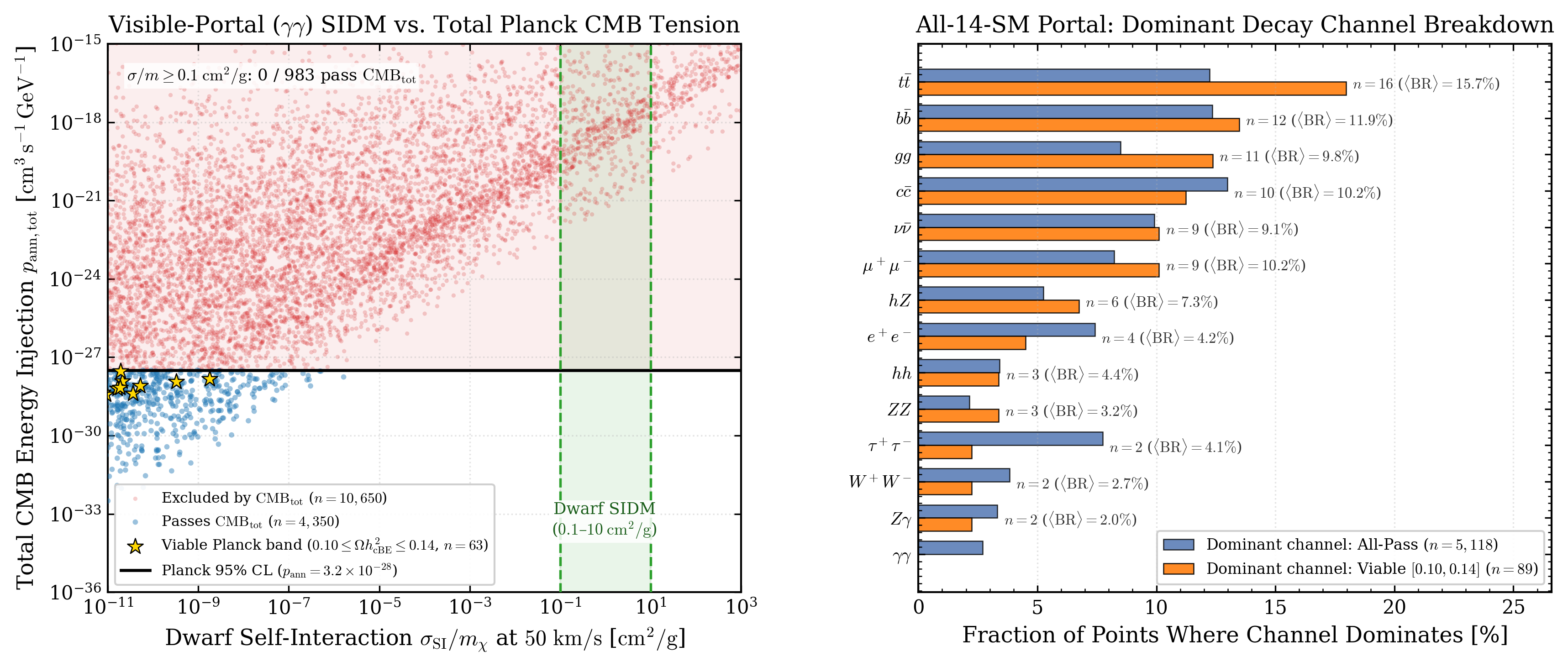}
\caption{Left: Total CMB energy injection $p_{\mathrm{ann,tot}}$ versus dwarf-galaxy self-interaction cross section per unit mass $\sigma_{\mathrm{SI}}/m_{\chi}$ at $50\,\mathrm{km/s}$ in the Pure $\gamma\gamma$ scan ($15{,}000$ points), with the Planck 95\% CL limit $p_{\mathrm{ann}}^{\mathrm{Planck}}=3.2\times 10^{-28}\,\mathrm{cm}^{3}\,\mathrm{s}^{-1}\,\mathrm{GeV}^{-1}$ shown as a solid horizontal line. While $983$ points reach $\sigma_{\mathrm{SI}}/m_{\chi}\ge 0.1\,\mathrm{cm}^{2}/\mathrm{g}$, none survive $\mathrm{CMB}_{\mathrm{tot}}$. Right: Dominant-channel breakdown across all 14 SM two-body channels in the $30{,}000$-point All-14-SM scan ($x_{\max}=x_{\mathrm{MRE}}$), comparing all constraint-passing points ($n=5{,}118$, blue) against the $89$ viable Planck-band points (orange), with viable dominant-channel counts and mean branching ratios annotated.}
\label{fig:sidm_allsm}
\end{figure}

Finally, Fig.~\ref{fig:sidm_allsm} highlights two key phenomenological insights from our visible-portal and all-channel scans. In the left panel, we plot the total CMB energy-injection parameter $p_{\mathrm{ann,tot}}$ versus the velocity-averaged dwarf-galaxy SIDM cross section per unit mass $\sigma_{\mathrm{SI}}/m_{\chi} \equiv \langle\sigma_{\mathrm{SI}}v\rangle/(m_{\chi}v)$ at $50\,\mathrm{km/s}$ for all $15{,}000$ points in the Pure $\gamma\gamma$ scan. Although the $SO(N)$ singlet Casimir boost drives $983$ points into or above the astrophysical dwarf-galaxy target ($\sigma_{\mathrm{SI}}/m_{\chi}\ge 0.1\,\mathrm{cm}^{2}/\mathrm{g}$)~\cite{SpergelSteinhardt2000,Kaplinghat2016,TulinYu2018}, $0$ of those $983$ points survive $\mathrm{CMB}_{\mathrm{tot}}$. This quantitatively proves that realizing TeV-scale SRDM self-interactions in a gauged $SO(N)$ UV completion requires either a secluded dark-radiation decay of $A_{\mu}^{a(0)}$ (as in Ref.~\cite{TangAbdughani2026JHEP}) or non-electromagnetic dark decays so that $p_{\mathrm{ann,tot}}$ is decoupled from recombination.

In the right panel of Fig.~\ref{fig:sidm_allsm}, we rank the dominant-channel fractions and mean $\Phi^{(2)}$ branching ratios across all 14 SM two-body channels for the $89$ viable Planck-band points in the $30{,}000$-point All-14-SM scan. Remarkably, $13$ distinct SM final states ($t\bar{t}$, $b\bar{b}$, $gg$, $c\bar{c}$, $\nu\bar{\nu}$, $\mu^{+}\mu^{-}$, $hZ$, $e^{+}e^{-}$, $ZZ$, $hh$, $\tau^{+}\tau^{-}$, $W^{+}W^{-}$, and $Z\gamma$) serve as the leading annihilation mode in viable Planck-band realizations---every two-body channel except loop-suppressed $\gamma\gamma$ ($\langle\mathrm{BR}_{\gamma\gamma}\rangle = 0.3\%$)---demonstrating the breadth of testable multi-messenger signatures within a single higher-symmetry UV framework.

\section{Conclusion}
\label{sec:conclusion}

We have constructed a UV-complete, symmetry-protected realization of Super-Resonant Dark Matter based on a 5D gauged $SO(N)$ symmetry compactified on the orbifold $S^{1}/(\mathbb{Z}_{2}\times\mathbb{Z}_{2}')$ for general $N\ge 3$. Our framework simultaneously resolves the three core theoretical bottlenecks of effective SRDM benchmarks:
\begin{enumerate}
    \item Natural $2:1$ resonance and light mediator: Orbifold boundary conditions automatically fix $m_{\Phi^{(2)}}=2m_{\chi^{(1)}}=2/R$ at tree level for an unsuppressed $s$-wave ($^{1}S_{0}$) $SO(N)$-singlet pseudoscalar resonance $\Phi^{(2)}$, while the zero-mode $SO(N)$ gauge bosons $A_{\mu}^{a(0)}$ acquire a small brane-localized mass $m_{A}\ll 1/R$ and mediate a Casimir-amplified singlet Yukawa potential $\alOne = \frac{N-1}{2}T_{F}\al$. One-loop 5D radiative corrections naturally generate $|\dM|/(2\mchi)\sim 10^{-5}$--$10^{-3}$ (automatically negative in the pure gauge-dominated limit $m_{5,\Phi}=0$, and positive in the shift-breaking/Yukawa regime), while brane kinetic mixing $\epsilon_{\mathrm{eff}}\gtrsim 2\times 10^{-11}$ cleanly resolves the BBN Ward-identity obstruction.
    \item Non-Abelian relic-ceiling breakthrough: Computing the exact $s$-wave annihilation $\chi\bar{\chi}\to A^{(0)}A^{(0)}$ shows that even after enforcing the thermal relic ceiling on $\al$, the maximum allowed singlet Sommerfeld strength grows as $\alpha_{\mathbf{1}}^{\max}\propto\sqrt{N-1}$, lifting the Abelian coupling bottleneck toward the TeV regime.
    \item Comprehensive multi-portal numerical validation: Using our validated standalone Python cBE solver with cancellation-free $d$-factored thermal averages integrated up to $x_{\max}=10^{10}$--$10^{13}$, we scanned $105{,}000$ points across $SO(3)$, $SO(4)$, and $SO(6)$ for six SM portal configurations ($99.998\%$ simultaneous nBE and cBE convergence). We observed continuous cBE/nBE relic suppression down to $1.03\times 10^{-10}$, identified $266$ fully viable Planck-band benchmarks ($0.10\le \Oh_{\mathrm{cBE,tot}}\le 0.14$) spanning Regime~I (exact/near-pole super-resonance) and Regime~II (detuned, Breit--Wigner-dominated), demonstrated that $25/266$ viable points lie above the Xenon neutrino fog within XLZD/DARWIN reach~\cite{DARWIN2016,XLZD2025} while Regime-II $\gamma\gamma$/$W^{+}W^{-}$ benchmarks fall within CTA reach~\cite{CTAGC2021,CTALines2024}, and confirmed across $983$ high-SIDM realizations that strong TeV-scale SIDM requires secluded dark-sector decays of $A^{(0)}$ to evade $\mathrm{CMB}_{\mathrm{tot}}$.
\end{enumerate}

\begin{acknowledgments}
This work is supported by the Natural Science Foundation of Xinjiang Uygur Autonomous Region of China (No.~2025D01C48), and the National Natural Science Foundation of the People's Republic of China (No.~12303002).
\end{acknowledgments}

\appendix
\section{\texorpdfstring{$SO(N)$}{SO(N)} Group-Theory Details and Worked Examples}
\label{app:son_examples}

Because the non-Abelian enhancement of both the Sommerfeld potential and the thermal relic ceiling depends directly on $SO(N)$ representation theory, we derive every group-theoretic factor explicitly from first principles for general $N\ge 3$ (see also Refs.~\cite{Cirelli2007,Beneke2015,Harz2018} for general non-Abelian Sommerfeld and bound-state decompositions), followed by explicit matrix checks for $SO(3)$ and $SO(4)$.

\subsection{Lie Algebra, Generators, and Normalization}

The special orthogonal group $SO(N)$ consists of all real $N\times N$ orthogonal matrices $O$ with $\det O = +1$, i.e., $O^{T}O = \mathbf{1}_{N}$. Writing an infinitesimal rotation near the identity as $O = \mathbf{1}_{N} + i \theta^{a} T^{a}$, the orthogonality condition $O^{T}O = \mathbf{1}_{N}$ implies $(T^{a})^{T} = -T^{a}$, while unitarity requires $(T^{a})^{\dagger} = T^{a}$. Hence the fundamental generators $T^{a}$ are purely imaginary, antisymmetric, Hermitian $N\times N$ matrices.

An $N\times N$ antisymmetric matrix has zeros on the diagonal and independent entries strictly above the diagonal, so the dimension of the Lie algebra (and of the adjoint representation $\mathbf{Adj}$) is
\be
d_{G} = \dim\bigl(SO(N)\bigr) = \frac{N(N-1)}{2}\,.
\label{eq:dim_SON}
\ee
Each generator corresponds to a rotation in a distinct two-dimensional plane $(p,q)$ with $1 \le p < q \le N$. Labeling the adjoint index $a \leftrightarrow (p,q)$, the explicit matrix elements in the fundamental representation $\mathbf{N}$ are
\be
\left(T^{(pq)}\right)_{ij} = -i\sqrt{\frac{T_{F}}{2}}\,\left(\delta_{ip}\delta_{jq} - \delta_{iq}\delta_{jp}\right)\,,
\label{eq:gen_explicit}
\ee
where $T_{F} > 0$ is the freely chosen trace normalization constant (conventional choices are $T_{F}=1$ or $T_{F}=2$; physical observables depend only on the combination $T_{F}\alpha_{4}$, and we set $T_{F}=1$ in our numerical scans). Direct verification of the trace normalization gives
\begin{equation}
\begin{split}
\mathrm{Tr}_{\mathbf{N}}\!\left(T^{(pq)} T^{(rs)}\right)
&= \sum_{i,j=1}^{N} \left(T^{(pq)}\right)_{ij}\left(T^{(rs)}\right)_{ji} \\
&= \frac{T_{F}}{2}\sum_{i,j}\left(\delta_{ip}\delta_{jq}-\delta_{iq}\delta_{jp}\right)\left(\delta_{jr}\delta_{is}-\delta_{js}\delta_{ir}\right)
= T_{F}\,\delta_{pr}\delta_{qs} = T_{F}\,\delta^{ab}\,.
\end{split}
\end{equation}

\subsection{Completeness Relation and Quadratic Casimir \texorpdfstring{$C_{2}(\mathbf{N})$}{C2(N)}}

The Fierz (completeness) relation for the sum over all $d_{G}$ generators is
\be
\sum_{a=1}^{d_{G}} \left(T^{a}\right)_{ij}\left(T^{a}\right)_{kl} = \frac{T_{F}}{2}\left(\delta_{il}\delta_{jk} - \delta_{ik}\delta_{jl}\right)\,.
\label{eq:fierz_SON}
\ee
Proof: Substitute Eq.~\eqref{eq:gen_explicit} into the left-hand side and note that summing over $p<q$ equals $\frac{1}{2}\sum_{p,q=1}^{N}$:
\begin{align}
\sum_{p<q}\left(T^{(pq)}\right)_{ij}\left(T^{(pq)}\right)_{kl}
&= -\frac{T_{F}}{4}\sum_{p,q=1}^{N}\left(\delta_{ip}\delta_{jq}-\delta_{iq}\delta_{jp}\right)\left(\delta_{kp}\delta_{lq}-\delta_{kq}\delta_{lp}\right) \nonumber\\
&= -\frac{T_{F}}{4}\left(2\delta_{ik}\delta_{jl} - 2\delta_{il}\delta_{jk}\right) = \frac{T_{F}}{2}\left(\delta_{il}\delta_{jk} - \delta_{ik}\delta_{jl}\right)\,.
\end{align}
Setting $j = k$ and summing over $j=1,\dots,N$ immediately yields the quadratic Casimir invariant $C_{2}(\mathbf{N})$ of the fundamental representation:
\be
\sum_{a=1}^{d_{G}} \left(T^{a} T^{a}\right)_{il} = \frac{T_{F}}{2}\left(\delta_{il}\sum_{j=1}^{N}\delta_{jj} - \delta_{il}\right) = \frac{N-1}{2}\,T_{F}\,\delta_{il}
\;\Longrightarrow\; C_{2}(\mathbf{N}) = \frac{N-1}{2}\,T_{F}\,.
\label{eq:C2_fund}
\ee
As a consistency check, $\mathrm{Tr}_{\mathbf{N}}\bigl(\sum_{a} T^{a}T^{a}\bigr) = N\,C_{2}(\mathbf{N}) = d_{G}\,T_{F} = \frac{N(N-1)}{2}T_{F}$.

\subsection{Two-Body Decomposition \texorpdfstring{$\mathbf{N}\otimes\mathbf{N} = \mathbf{1}\oplus\mathbf{A}\oplus\mathbf{S}$}{N x N = 1 + A + S} and Yukawa Potentials}

Because the fundamental representation of $SO(N)$ is real ($\bar{\mathbf{N}}\cong\mathbf{N}$, since $(T^{a})^{*} = -T^{a}$ is already the antifundamental generator), a particle-antiparticle pair $|\chi_{i}\bar{\chi}_{j}\rangle$ transforms as a rank-2 tensor $M_{ij}$ in $\mathbf{N}\otimes\mathbf{N}$. Any $N\times N$ matrix $M_{ij}$ decomposes uniquely into three orthogonal, $SO(N)$-irreducible pieces:
\be
M_{ij} = \underbrace{\frac{1}{N}\,\delta_{ij}\,\mathrm{Tr}(M)}_{\mathbf{1}\;\text{(Singlet)},\; d_{\mathbf{1}}=1}
\;+\; \underbrace{\frac{1}{2}\left(M_{ij} - M_{ji}\right)}_{\mathbf{A}\;\text{(Antisymmetric / Adjoint)},\; d_{\mathbf{A}}=\frac{N(N-1)}{2}}
\;+\; \underbrace{\left[\frac{1}{2}\left(M_{ij} + M_{ji}\right) - \frac{1}{N}\delta_{ij}\mathrm{Tr}(M)\right]}_{\mathbf{S}\;\text{(Symmetric Traceless)},\; d_{\mathbf{S}}=\frac{N(N+1)}{2}-1}\,.
\label{eq:tensor_decomp}
\ee
Counting dimensions confirms $1 + \frac{N(N-1)}{2} + \left(\frac{N(N+1)}{2}-1\right) = N^{2}$.

When a dark matter particle $\chi_{i}$ and antiparticle $\bar{\chi}_{j}$ exchange a zero-mode $SO(N)$ gauge boson $A_{\mu}^{a(0)}$ in the $t$-channel, the tree-level non-relativistic potential matrix acting on $M_{ij}$ is proportional to the group-theory operator
\be
\left(\mathcal{O}_{\mathrm{pot}} M\right)_{ij} \equiv -\sum_{a=1}^{d_{G}} \left(T^{a}\right)_{ik} M_{kl} \left(-T^{a}\right)_{lj} = \sum_{a=1}^{d_{G}} \left(T^{a} M T^{a}\right)_{ij}\,.
\label{eq:O_pot}
\ee
Because $(T^{a})^{T} = -T^{a}$, this operator is identical to the standard Casimir formula $\mathbf{T}_{1}\cdot\mathbf{T}_{2} = \frac{1}{2}\left[C_{2}(R) - 2C_{2}(\mathbf{N})\right]$, so the static Yukawa potential in irreducible channel $R \in \{\mathbf{1}, \mathbf{A}, \mathbf{S}\}$ is
\be
V_{R}(r) = -\frac{\alpha_{R}}{r}\,e^{-m_{A} r}\,, \qquad \alpha_{R} = \left[C_{2}(\mathbf{N}) - \frac{1}{2}C_{2}(R)\right]\alpha_{4}\,.
\label{eq:VR_general}
\ee
Applying the Fierz identity~\eqref{eq:fierz_SON} directly to Eq.~\eqref{eq:O_pot} with $(T^{a})_{ik}(T^{a})_{lj} = \frac{T_{F}}{2}(\delta_{ij}\delta_{kl} - \delta_{il}\delta_{kj})$ yields
\be
\left(\sum_{a} T^{a} M T^{a}\right)_{ij} = \frac{T_{F}}{2}\Bigl(\delta_{ij}\,\mathrm{Tr}(M) - M_{ji}\Bigr)\,.
\label{eq:master_eigen}
\ee
Evaluating Eq.~\eqref{eq:master_eigen} on each of the three irreducible subspaces immediately yields every eigenvalue:
\begin{enumerate}
    \item \textbf{Singlet $\mathbf{1}$ ($M_{ij} = \delta_{ij}$, $\mathrm{Tr}(M)=N$, $M_{ji}=\delta_{ij}$):}
    \begin{equation}
    \begin{split}
    \frac{T_{F}}{2}(N\delta_{ij} - \delta_{ij}) &= +\frac{N-1}{2}\,T_{F}\,\delta_{ij} \\
    \;\Longrightarrow\; \alOne &= +\frac{N-1}{2}\,T_{F}\,\al \quad (\text{maximally attractive, scales as } N)\,.
    \end{split}
    \label{eq:alpha1}
    \end{equation}
    \item \textbf{Antisymmetric / Adjoint $\mathbf{A}$ ($\mathrm{Tr}(M)=0$, $M_{ji}=-M_{ij}$):}
    \begin{equation}
    \begin{split}
    \frac{T_{F}}{2}(0 - (-M_{ij})) &= +\frac{1}{2}\,T_{F}\,M_{ij} \\
    \;\Longrightarrow\; \alAdj &= +\frac{1}{2}\,T_{F}\,\al \quad (\text{weakly attractive, } N\text{-independent})\,.
    \end{split}
    \label{eq:alphaA}
    \end{equation}
    \item \textbf{Symmetric Traceless $\mathbf{S}$ ($\mathrm{Tr}(M)=0$, $M_{ji}=+M_{ij}$):}
    \begin{equation}
    \begin{split}
    \frac{T_{F}}{2}(0 - M_{ij}) &= -\frac{1}{2}\,T_{F}\,M_{ij} \\
    \;\Longrightarrow\; \alSym &= -\frac{1}{2}\,T_{F}\,\al \quad (\text{weakly repulsive})\,.
    \end{split}
    \label{eq:alphaS}
    \end{equation}
\end{enumerate}
As an exact algebraic cross-check, the dimension-weighted trace of the potential operator vanishes:
\be
\sum_{R\in\{\mathbf{1},\mathbf{A},\mathbf{S}\}} d_{R}\,\alpha_{R}
= \left[1\cdot\frac{N-1}{2} + \frac{N(N-1)}{2}\cdot\frac{1}{2} + \left(\frac{N(N+1)}{2}-1\right)\cdot\left(-\frac{1}{2}\right)\right]T_{F}\alpha_{4} = 0\,.
\ee

\subsection{Explicit Check for \texorpdfstring{$SO(3)$ ($N=3$, $d_{G}=3$)}{SO(3) (N=3, dG=3)}}

For $SO(3)$, there are $d_{G} = \frac{3\cdot 2}{2} = 3$ generators corresponding to rotations in the $(2,3)$, $(3,1)$, and $(1,2)$ planes. From Eq.~\eqref{eq:gen_explicit} with $T_{F}=1$:
\be
T^{1} = \frac{1}{\sqrt{2}}\begin{pmatrix} 0 & 0 & 0 \\ 0 & 0 & -i \\ 0 & i & 0 \end{pmatrix},\quad
T^{2} = \frac{1}{\sqrt{2}}\begin{pmatrix} 0 & 0 & i \\ 0 & 0 & 0 \\ -i & 0 & 0 \end{pmatrix},\quad
T^{3} = \frac{1}{\sqrt{2}}\begin{pmatrix} 0 & -i & 0 \\ i & 0 & 0 \\ 0 & 0 & 0 \end{pmatrix}\,.
\ee
Direct matrix multiplication verifies $\mathrm{Tr}(T^{a}T^{b}) = \delta^{ab}$ and
\be
\sum_{a=1}^{3} (T^{a})^{2} = \frac{1}{2}\begin{pmatrix} 2 & 0 & 0 \\ 0 & 2 & 0 \\ 0 & 0 & 2 \end{pmatrix} = 1\cdot\mathbf{1}_{3} \;\Longrightarrow\; C_{2}(\mathbf{3}) = \frac{3-1}{2} = 1\,.
\ee
The two-body tensor product decomposes as $\mathbf{3}\otimes\mathbf{3} = \mathbf{1}\oplus\mathbf{3}_{\mathbf{A}}\oplus\mathbf{5}_{\mathbf{S}}$ (familiar from adding two spin-$1$ angular momenta: $1\otimes 1 = 0\oplus 1\oplus 2$), with exact Yukawa couplings from Eqs.~\eqref{eq:alpha1}--\eqref{eq:alphaS}:
\be
\alOne = +1.0\,\al\,, \qquad \alAdj = +0.5\,\al\,, \qquad \alSym = -0.5\,\al\,.
\ee
Checking the trace sum: $1\cdot(+1.0) + 3\cdot(+0.5) + 5\cdot(-0.5) = 1 + 1.5 - 2.5 = 0$.

\subsection{Explicit Check for \texorpdfstring{$SO(4)$ ($N=4$, $d_{G}=6$)}{SO(4) (N=4, dG=6)}}

For $SO(4)\simeq [SU(2)_{L}\times SU(2)_{R}]/\mathbb{Z}_{2}$, there are $d_{G} = \frac{4\cdot 3}{2} = 6$ antisymmetric $4\times 4$ generators $T^{(pq)}$ ($1\le p < q\le 4$). Using Eq.~\eqref{eq:C2_fund} with $T_{F}=1$:
\be
C_{2}(\mathbf{4}) = \frac{4-1}{2} = \frac{3}{2}\,, \qquad N\,C_{2}(\mathbf{4}) = 4\cdot\frac{3}{2} = 6 = d_{G}\,T_{F}\,.
\ee
The $16$-dimensional two-body space decomposes as $\mathbf{4}\otimes\mathbf{4} = \mathbf{1}\oplus\mathbf{6}_{\mathbf{A}}\oplus\mathbf{9}_{\mathbf{S}}$, with Yukawa couplings:
\be
\alOne = +1.5\,\al\,, \qquad \alAdj = +0.5\,\al\,, \qquad \alSym = -0.5\,\al\,.
\ee
Checking the trace sum: $1\cdot(+1.5) + 6\cdot(+0.5) + 9\cdot(-0.5) = 1.5 + 3.0 - 4.5 = 0$. Notice that already at $SO(4)$, the singlet Sommerfeld coupling $\alOne = 1.5\,\al$ is $3\times$ stronger than the adjoint channel, and at $SO(6)$ ($d_{G}=15$, $\mathbf{6}\otimes\mathbf{6}=\mathbf{1}\oplus\mathbf{15}_{\mathbf{A}}\oplus\mathbf{20}_{\mathbf{S}}$) it reaches $\alOne = 2.5\,\al$ ($5\times$ stronger than $\alAdj$).

\bibliographystyle{apsrev4-1}
\bibliography{references}

@article{Planck2018,
    author = "Aghanim, N. and others",
    collaboration = "Planck",
    title = "{Planck 2018 results. VI. Cosmological parameters}",
    eprint = "1807.06209",
    archivePrefix = "arXiv",
    primaryClass = "astro-ph.CO",
    journal = "Astron. Astrophys.",
    volume = "641",
    pages = "A6",
    year = "2020",
    note = "[Erratum: Astron. Astrophys. 652, C4 (2021)]"
}

@article{LeeWeinberg1977,
    author = "Lee, Benjamin W. and Weinberg, Steven",
    title = "{Cosmological Lower Bound on Heavy-Neutrino Masses}",
    journal = "Phys. Rev. Lett.",
    volume = "39",
    pages = "165--168",
    year = "1977"
}

@article{Jungman1996,
    author = "Jungman, Gerard and Kamionkowski, Marc and Griest, Kim",
    title = "{Supersymmetric dark matter}",
    eprint = "hep-ph/9506380",
    archivePrefix = "arXiv",
    journal = "Phys. Rept.",
    volume = "267",
    pages = "195--373",
    year = "1996"
}

@article{Bertone2005,
    author = "Bertone, Gianfranco and Hooper, Dan and Silk, Joseph",
    title = "{Particle dark matter: Evidence, candidates and constraints}",
    eprint = "hep-ph/0404175",
    archivePrefix = "arXiv",
    journal = "Phys. Rept.",
    volume = "405",
    pages = "279--390",
    year = "2005"
}

@article{Steigman2012,
    author = "Steigman, Gary and Dasgupta, Basudeb and Beacom, John F.",
    title = "{Precise Relic WIMP Abundance and its Impact on Searches for Dark Matter Annihilation}",
    eprint = "1204.3622",
    archivePrefix = "arXiv",
    primaryClass = "hep-ph",
    journal = "Phys. Rev. D",
    volume = "86",
    pages = "023506",
    year = "2012"
}

@article{GondoloGelmini1991,
    author = "Gondolo, Paolo and Gelmini, Graciela",
    title = "{Cosmic abundances of stable particles: Improved analysis}",
    journal = "Nucl. Phys. B",
    volume = "360",
    pages = "145--179",
    year = "1991"
}

@article{EdsjoGondolo1997,
    author = "Edsj{\"o}, Joakim and Gondolo, Paolo",
    title = "{Neutralino relic density including coannihilations}",
    eprint = "hep-ph/9704361",
    archivePrefix = "arXiv",
    journal = "Phys. Rev. D",
    volume = "56",
    pages = "1879--1894",
    year = "1997"
}

@article{GriestKamionkowski1990,
    author = "Griest, Kim and Kamionkowski, Marc",
    title = "{Unitarity Limits on the Mass and Radius of Dark-Matter Particles}",
    journal = "Phys. Rev. Lett.",
    volume = "64",
    pages = "615",
    year = "1990"
}

@article{Drees2015,
    author = "Drees, Manuel and Hajkarim, Fazlollah and Schmitz, Ernany Rossi",
    title = "{The Effects of QCD Equation of State on the Relic Density of WIMP Dark Matter}",
    eprint = "1503.03513",
    archivePrefix = "arXiv",
    primaryClass = "hep-ph",
    journal = "JCAP",
    volume = "06",
    pages = "025",
    year = "2015"
}

@article{Sommerfeld1931,
    author = "Sommerfeld, A.",
    title = "{{\"U}ber die Beugung und Bremsung der Elektronen}",
    journal = "Ann. Phys.",
    volume = "403",
    pages = "257--330",
    year = "1931"
}

@article{Hisano2004,
    author = "Hisano, Junji and Matsumoto, Shigeki and Nojiri, Mihoko M.",
    title = "{Explosive dark matter annihilation}",
    eprint = "hep-ph/0307216",
    archivePrefix = "arXiv",
    journal = "Phys. Rev. Lett.",
    volume = "92",
    pages = "031303",
    year = "2004"
}

@article{Hisano2005,
    author = "Hisano, Junji and Matsumoto, Shigeki and Nojiri, Mihoko M. and Saito, Osamu",
    title = "{Non-perturbative effect on dark matter annihilation and gamma ray signature from galactic center}",
    eprint = "hep-ph/0412403",
    archivePrefix = "arXiv",
    journal = "Phys. Rev. D",
    volume = "71",
    pages = "063528",
    year = "2005"
}

@article{Cirelli2007,
    author = "Cirelli, Marco and Strumia, Alessandro and Tamburini, Matteo",
    title = "{Cosmology and Astrophysics of Minimal Dark Matter}",
    eprint = "0706.4071",
    archivePrefix = "arXiv",
    primaryClass = "hep-ph",
    journal = "Nucl. Phys. B",
    volume = "787",
    pages = "152--175",
    year = "2007"
}

@article{ArkaniHamed2009,
    author = "Arkani-Hamed, Nima and Finkbeiner, Douglas P. and Slatyer, Tracy R. and Weiner, Neal",
    title = "{A Theory of Dark Matter}",
    eprint = "0810.0713",
    archivePrefix = "arXiv",
    primaryClass = "hep-ph",
    journal = "Phys. Rev. D",
    volume = "79",
    pages = "015014",
    year = "2009"
}

@article{Slatyer2010,
    author = "Slatyer, Tracy R.",
    title = "{The Sommerfeld enhancement for dark matter with an excited state}",
    eprint = "0910.5713",
    archivePrefix = "arXiv",
    primaryClass = "hep-ph",
    journal = "JCAP",
    volume = "02",
    pages = "028",
    year = "2010"
}

@article{Feng2010,
    author = "Feng, Jonathan L. and Kaplinghat, Manoj and Yu, Hai-Bo",
    title = "{Sommerfeld Enhancements for Thermal Relic Dark Matter}",
    eprint = "1005.4678",
    archivePrefix = "arXiv",
    primaryClass = "hep-ph",
    journal = "Phys. Rev. D",
    volume = "82",
    pages = "083525",
    year = "2010"
}

@article{Cassel2010,
    author = "Cassel, S.",
    title = "{Sommerfeld factor for arbitrary partial wave processes}",
    eprint = "0903.5307",
    archivePrefix = "arXiv",
    primaryClass = "hep-ph",
    journal = "J. Phys. G",
    volume = "37",
    pages = "105009",
    year = "2010"
}

@article{vonHarling2014,
    author = "von Harling, Benedict and Petraki, Kalliopi",
    title = "{Bound-state formation for thermal relic dark matter and unitarity}",
    eprint = "1407.7874",
    archivePrefix = "arXiv",
    primaryClass = "hep-ph",
    journal = "JCAP",
    volume = "12",
    pages = "033",
    year = "2014"
}

@article{Beneke2015,
    author = "Beneke, M. and Hellmann, C. and Ruiz-Femenia, P.",
    title = "{Heavy neutralino relic abundance with Sommerfeld enhancements -- a study of pMSSM scenarios}",
    eprint = "1411.6924",
    archivePrefix = "arXiv",
    primaryClass = "hep-ph",
    journal = "JHEP",
    volume = "05",
    pages = "115",
    year = "2015"
}

@article{Harz2018,
    author = "Harz, Julia and Petraki, Kalliopi",
    title = "{Radiative bound-state formation in unbroken perturbative non-Abelian theories and implications for dark matter}",
    eprint = "1805.01200",
    archivePrefix = "arXiv",
    primaryClass = "hep-ph",
    journal = "JHEP",
    volume = "07",
    pages = "096",
    year = "2018"
}

@article{Feldman2009,
    author = "Feldman, Daniel and Liu, Zuowei and Nath, Pran",
    title = "{PAMELA Positron Excess as a Signal from the Hidden Sector}",
    eprint = "0810.5762",
    archivePrefix = "arXiv",
    primaryClass = "hep-ph",
    journal = "Phys. Rev. D",
    volume = "79",
    pages = "063509",
    year = "2009"
}

@article{Ibe2009,
    author = "Ibe, Masahiro and Murayama, Hitoshi and Yanagida, T. T.",
    title = "{Breit-Wigner Enhancement of Dark Matter Annihilation}",
    eprint = "0812.0072",
    archivePrefix = "arXiv",
    primaryClass = "hep-ph",
    journal = "Phys. Rev. D",
    volume = "79",
    pages = "095009",
    year = "2009"
}

@article{GuoWu2009,
    author = "Guo, Wan-Lei and Wu, Yue-Liang",
    title = "{Enhancement of Dark Matter Annihilation via Breit-Wigner Resonance}",
    eprint = "0901.1450",
    archivePrefix = "arXiv",
    primaryClass = "hep-ph",
    journal = "Phys. Rev. D",
    volume = "79",
    pages = "055012",
    year = "2009"
}

@article{DuchGrzadkowski2017,
    author = "Duch, Mateusz and Grzadkowski, Bohdan",
    title = "{Resonance enhancement of dark matter interactions: the case for early kinetic decoupling and velocity dependent resonance width}",
    eprint = "1705.10777",
    archivePrefix = "arXiv",
    primaryClass = "hep-ph",
    journal = "JHEP",
    volume = "09",
    pages = "159",
    year = "2017"
}

@article{BringmannHofmann2007,
    author = "Bringmann, Torsten and Hofmann, Stefan",
    title = "{Thermal decoupling of WIMPs from first principles}",
    eprint = "hep-ph/0612238",
    archivePrefix = "arXiv",
    journal = "JCAP",
    volume = "04",
    pages = "016",
    year = "2007",
    note = "[Erratum: JCAP 03, E02 (2016)]"
}

@article{Bringmann2009,
    author = "Bringmann, Torsten",
    title = "{Particle Models and the Small-Scale Structure of Dark Matter}",
    eprint = "0903.0189",
    archivePrefix = "arXiv",
    primaryClass = "astro-ph.CO",
    journal = "New J. Phys.",
    volume = "11",
    pages = "105027",
    year = "2009"
}

@article{Gondolo2012,
    author = "Gondolo, Paolo and Hisano, Junji and Kadota, Kenji",
    title = "{The Effect of quark interactions on dark matter kinetic decoupling and the mass of the smallest dark halos}",
    eprint = "1205.1914",
    archivePrefix = "arXiv",
    primaryClass = "hep-ph",
    journal = "Phys. Rev. D",
    volume = "86",
    pages = "083523",
    year = "2012"
}

@article{Binder2017,
    author = "Binder, Tobias and Bringmann, Torsten and Gustafsson, Michael and Hryczuk, Andrzej",
    title = "{Early kinetic decoupling of dark matter: when the standard way of calculating the thermal relic density fails}",
    eprint = "1706.07433",
    archivePrefix = "arXiv",
    primaryClass = "astro-ph.CO",
    journal = "Phys. Rev. D",
    volume = "96",
    pages = "115010",
    year = "2017",
    note = "[Erratum: Phys. Rev. D 101, 099901 (2020)]"
}

@article{AlaMattinen2020,
    author = "Ala-Mattinen, Kimmo and Kainulainen, Kimmo",
    title = "{Precision calculations of dark matter relic abundance}",
    eprint = "1912.02870",
    archivePrefix = "arXiv",
    primaryClass = "hep-ph",
    journal = "JCAP",
    volume = "09",
    pages = "040",
    year = "2020"
}

@article{Binder2021DRAKE,
    author = "Binder, Tobias and Bringmann, Torsten and Gustafsson, Michael and Hryczuk, Andrzej",
    title = "{Dark matter relic abundance beyond kinetic equilibrium}",
    eprint = "2103.01944",
    archivePrefix = "arXiv",
    primaryClass = "hep-ph",
    journal = "Eur. Phys. J. C",
    volume = "81",
    pages = "577",
    year = "2021"
}

@article{Abe2020,
    author = "Abe, Tomohiro",
    title = "{Effect of the early kinetic decoupling in a fermionic dark matter model}",
    eprint = "2004.10041",
    archivePrefix = "arXiv",
    primaryClass = "hep-ph",
    journal = "Phys. Rev. D",
    volume = "102",
    pages = "035018",
    year = "2020"
}

@article{Beneke2023,
    author = "Beneke, Martin and Lederer, Stefan and Urban, Kai",
    title = "{Sommerfeld enhancement of resonant dark matter annihilation}",
    eprint = "2209.14343",
    archivePrefix = "arXiv",
    primaryClass = "hep-ph",
    journal = "Phys. Lett. B",
    volume = "839",
    pages = "137773",
    year = "2023"
}

@article{Abdughani2025PRD,
    author = "Abdughani, Murat and Tang, Shi-Song and Tursun, Kadirya and Zhu, Bin",
    title = "{Neutrinophilic super-resonant dark matter}",
    eprint = "2505.14491",
    archivePrefix = "arXiv",
    primaryClass = "hep-ph",
    journal = "Phys. Rev. D",
    volume = "112",
    pages = "095047",
    year = "2025"
}

@article{TangAbdughani2026JHEP,
    author = "Tang, Shi-Song and Abdughani, Murat",
    title = "{Self-interaction of super-resonant dark matter}",
    eprint = "2511.09306",
    archivePrefix = "arXiv",
    primaryClass = "hep-ph",
    journal = "JHEP",
    volume = "05",
    pages = "201",
    year = "2026"
}

@article{SpergelSteinhardt2000,
    author = "Spergel, David N. and Steinhardt, Paul J.",
    title = "{Observational evidence for self-interacting cold dark matter}",
    eprint = "astro-ph/9909386",
    archivePrefix = "arXiv",
    journal = "Phys. Rev. Lett.",
    volume = "84",
    pages = "3760--3763",
    year = "2000"
}

@article{TulinYuZurek2013,
    author = "Tulin, Sean and Yu, Hai-Bo and Zurek, Kathryn M.",
    title = "{Beyond Collisionless Dark Matter: Particle Physics Dynamics for Dark Matter Halo Structure}",
    eprint = "1302.3898",
    archivePrefix = "arXiv",
    primaryClass = "hep-ph",
    journal = "Phys. Rev. D",
    volume = "87",
    pages = "115007",
    year = "2013"
}

@article{Kaplinghat2016,
    author = "Kaplinghat, Manoj and Tulin, Sean and Yu, Hai-Bo",
    title = "{Dark Matter Halos as Particle Colliders: Unified Solution to Small-Scale Structure Puzzles from Dwarfs to Clusters}",
    eprint = "1508.03339",
    archivePrefix = "arXiv",
    primaryClass = "astro-ph.CO",
    journal = "Phys. Rev. Lett.",
    volume = "116",
    pages = "041302",
    year = "2016"
}

@article{TulinYu2018,
    author = "Tulin, Sean and Yu, Hai-Bo",
    title = "{Dark Matter Self-interactions and Small Scale Structure}",
    eprint = "1705.02358",
    archivePrefix = "arXiv",
    primaryClass = "hep-ph",
    journal = "Phys. Rept.",
    volume = "730",
    pages = "1--57",
    year = "2018"
}

@article{Chu2019,
    author = "Chu, Xiaoyong and Garcia-Cely, Camilo and Murayama, Hitoshi",
    title = "{Velocity Dependence from Resonant Self-Interacting Dark Matter}",
    eprint = "1810.04709",
    archivePrefix = "arXiv",
    primaryClass = "hep-ph",
    journal = "Phys. Rev. Lett.",
    volume = "122",
    pages = "071103",
    year = "2019"
}

@article{Chu2020,
    author = "Chu, Xiaoyong and Garcia-Cely, Camilo and Murayama, Hitoshi",
    title = "{A Practical and Consistent Parametrization of Dark Matter Self-Interactions}",
    eprint = "1908.06067",
    archivePrefix = "arXiv",
    primaryClass = "hep-ph",
    journal = "JCAP",
    volume = "06",
    pages = "043",
    year = "2020"
}

@article{Hosotani1983,
    author = "Hosotani, Yutaka",
    title = "{Dynamical Mass Generation by Compact Extra Dimensions}",
    journal = "Phys. Lett. B",
    volume = "126",
    pages = "309--313",
    year = "1983"
}

@article{Kawamura2001,
    author = "Kawamura, Yoshiharu",
    title = "{Triplet-doublet splitting, proton stability and extra dimension}",
    eprint = "hep-ph/0012125",
    archivePrefix = "arXiv",
    journal = "Prog. Theor. Phys.",
    volume = "105",
    pages = "999--1006",
    year = "2001"
}

@article{Barbieri2001,
    author = "Barbieri, Riccardo and Hall, Lawrence J. and Nomura, Yasunori",
    title = "{A Constrained standard model from a compact extra dimension}",
    eprint = "hep-ph/0011311",
    archivePrefix = "arXiv",
    journal = "Phys. Rev. D",
    volume = "63",
    pages = "105007",
    year = "2001"
}

@article{HallNomura2001,
    author = "Hall, Lawrence J. and Nomura, Yasunori",
    title = "{Gauge unification in higher dimensions}",
    eprint = "hep-ph/0103125",
    archivePrefix = "arXiv",
    journal = "Phys. Rev. D",
    volume = "64",
    pages = "055003",
    year = "2001"
}

@article{Appelquist2001,
    author = "Appelquist, Thomas and Cheng, Hsin-Chia and Dobrescu, Bogdan A.",
    title = "{Bounds on universal extra dimensions}",
    eprint = "hep-ph/0012100",
    archivePrefix = "arXiv",
    journal = "Phys. Rev. D",
    volume = "64",
    pages = "035002",
    year = "2001"
}

@article{ChengMatchevSchmaltz2002,
    author = "Cheng, Hsin-Chia and Matchev, Konstantin T. and Schmaltz, Martin",
    title = "{Radiative corrections to Kaluza-Klein masses}",
    eprint = "hep-ph/0204342",
    archivePrefix = "arXiv",
    journal = "Phys. Rev. D",
    volume = "66",
    pages = "036005",
    year = "2002"
}

@article{ChengFengMatchev2002,
    author = "Cheng, Hsin-Chia and Feng, Jonathan L. and Matchev, Konstantin T.",
    title = "{Kaluza-Klein dark matter}",
    eprint = "hep-ph/0207125",
    archivePrefix = "arXiv",
    journal = "Phys. Rev. Lett.",
    volume = "89",
    pages = "211301",
    year = "2002"
}

@article{ServantTait2003,
    author = "Servant, Geraldine and Tait, Tim M. P.",
    title = "{Is the lightest Kaluza-Klein particle a viable dark matter candidate?}",
    eprint = "hep-ph/0206071",
    archivePrefix = "arXiv",
    journal = "Nucl. Phys. B",
    volume = "650",
    pages = "391--419",
    year = "2003"
}

@article{HooperProfumo2007,
    author = "Hooper, Dan and Profumo, Stefano",
    title = "{Dark Matter and Collider Phenomenology of Universal Extra Dimensions}",
    eprint = "hep-ph/0701197",
    archivePrefix = "arXiv",
    journal = "Phys. Rept.",
    volume = "453",
    pages = "29--115",
    year = "2007"
}

@article{LeeTsai2026,
    author = "Lee, Hyun Min and Tsai, Yue-Lin Sming",
    title = "{Naturally resonant dark matter from extra dimensions}",
    eprint = "2504.00076",
    archivePrefix = "arXiv",
    primaryClass = "hep-ph",
    journal = "Phys. Rev. D",
    volume = "114",
    pages = "L011701",
    year = "2026"
}

@article{Holdom1986,
    author = "Holdom, Bob",
    title = "{Two $U(1)$'s and Epsilon Charge Shifts}",
    journal = "Phys. Lett. B",
    volume = "166",
    pages = "196--198",
    year = "1986"
}

@article{Pospelov2008,
    author = "Pospelov, Maxim and Ritz, Adam and Voloshin, Mikhail B.",
    title = "{Secluded WIMP Dark Matter}",
    eprint = "0711.4866",
    archivePrefix = "arXiv",
    primaryClass = "hep-ph",
    journal = "Phys. Lett. B",
    volume = "662",
    pages = "53--61",
    year = "2008"
}

@book{Fabbrichesi2020,
    author = "Fabbrichesi, Marco and Gabrielli, Emidio and Lanfranchi, Gaia",
    title = "{The Physics of the Dark Photon: A Primer}",
    publisher = "Springer",
    series = "SpringerBriefs in Physics",
    eprint = "2005.01515",
    archivePrefix = "arXiv",
    primaryClass = "hep-ph",
    year = "2020"
}

@article{Slatyer2016I,
    author = "Slatyer, Tracy R.",
    title = "{Indirect dark matter signatures in the cosmic dark ages. I. Generalizing the bound on $s$-wave dark matter annihilation from Planck results}",
    eprint = "1506.03811",
    archivePrefix = "arXiv",
    primaryClass = "astro-ph.CO",
    journal = "Phys. Rev. D",
    volume = "93",
    pages = "023527",
    year = "2016"
}

@article{Slatyer2016II,
    author = "Slatyer, Tracy R.",
    title = "{Indirect dark matter signatures in the cosmic dark ages. II. Ionization, heating, and photon production from arbitrary energy injections}",
    eprint = "1506.03812",
    archivePrefix = "arXiv",
    primaryClass = "astro-ph.CO",
    journal = "Phys. Rev. D",
    volume = "93",
    pages = "023521",
    year = "2016"
}

@article{Cirelli2011PPPC,
    author = "Cirelli, Marco and Corcella, Gennaro and Hektor, Andi and Hutsi, Gert and Kadastik, Mario and Panci, Paolo and Raidal, Martti and Sala, Filippo and Strumia, Alessandro",
    title = "{PPPC 4 DM ID: A Poor Particle Physicist Cookbook for Dark Matter Indirect Detection}",
    eprint = "1012.4515",
    archivePrefix = "arXiv",
    primaryClass = "hep-ph",
    journal = "JCAP",
    volume = "03",
    pages = "051",
    year = "2011",
    note = "[Erratum: JCAP 10, E01 (2012)]"
}

@article{Jedamzik2006,
    author = "Jedamzik, Karsten",
    title = "{Big bang nucleosynthesis constraints on hadronically and electromagnetically decaying relic neutral particles}",
    eprint = "hep-ph/0604251",
    archivePrefix = "arXiv",
    journal = "Phys. Rev. D",
    volume = "74",
    pages = "103509",
    year = "2006"
}

@article{Kawasaki2018,
    author = "Kawasaki, Masahiro and Kohri, Kazunori and Moroi, Takeo and Takaesu, Yoshitaro",
    title = "{Revisiting Big-Bang Nucleosynthesis Constraints on Long-Lived Decaying Particles}",
    eprint = "1709.01211",
    archivePrefix = "arXiv",
    primaryClass = "hep-ph",
    journal = "Phys. Rev. D",
    volume = "97",
    pages = "023502",
    year = "2018"
}

@article{Sehgal2019,
    author = "Sehgal, Neelima and others",
    title = "{CMB-HD: An Ultra-Deep, High-Resolution Millimeter-Wave Survey Over Half the Sky}",
    eprint = "1906.10134",
    archivePrefix = "arXiv",
    primaryClass = "astro-ph.CO",
    journal = "Bull. Am. Astron. Soc.",
    volume = "51",
    pages = "6",
    year = "2019"
}

@misc{CMBHD2022,
    author = "Aiola, Simone and others",
    collaboration = "CMB-HD",
    title = "{Snowmass2021 CMB-HD White Paper}",
    eprint = "2203.05728",
    archivePrefix = "arXiv",
    primaryClass = "astro-ph.CO",
    year = "2022"
}

@article{LZ2023,
    author = "Aalbers, J. and others",
    collaboration = "LZ",
    title = "{First Dark Matter Search Results from the LUX-ZEPLIN (LZ) Experiment}",
    eprint = "2207.03764",
    archivePrefix = "arXiv",
    primaryClass = "hep-ex",
    journal = "Phys. Rev. Lett.",
    volume = "131",
    pages = "041002",
    year = "2023"
}

@article{LZ2025,
    author = "Aalbers, J. and others",
    collaboration = "LZ",
    title = "{Dark Matter Search Results from 4.2 Tonne-Years of Exposure of the LUX-ZEPLIN (LZ) Experiment}",
    eprint = "2410.17036",
    archivePrefix = "arXiv",
    primaryClass = "hep-ex",
    journal = "Phys. Rev. Lett.",
    volume = "135",
    pages = "011802",
    year = "2025"
}

@article{XENONnT2023,
    author = "Aprile, E. and others",
    collaboration = "XENON",
    title = "{First Dark Matter Search with Nuclear Recoils from the XENONnT Experiment}",
    eprint = "2303.14729",
    archivePrefix = "arXiv",
    primaryClass = "hep-ex",
    journal = "Phys. Rev. Lett.",
    volume = "131",
    pages = "041003",
    year = "2023"
}

@article{PandaX4T2025,
    author = "Bo, Zihao and others",
    collaboration = "PandaX",
    title = "{Dark Matter Search Results from 1.54 Tonne$\cdot$Year Exposure of PandaX-4T}",
    eprint = "2408.00664",
    archivePrefix = "arXiv",
    primaryClass = "hep-ex",
    journal = "Phys. Rev. Lett.",
    volume = "134",
    pages = "011805",
    year = "2025"
}

@article{DARWIN2016,
    author = "Aalbers, J. and others",
    collaboration = "DARWIN",
    title = "{DARWIN: towards the ultimate dark matter detector}",
    eprint = "1606.07001",
    archivePrefix = "arXiv",
    primaryClass = "astro-ph.IM",
    journal = "JCAP",
    volume = "11",
    pages = "017",
    year = "2016"
}

@article{XLZD2025,
    author = "Aalbers, J. and others",
    collaboration = "XLZD",
    title = "{The XLZD Design Book: Towards the Next-Generation Liquid Xenon Observatory for Dark Matter and Neutrino Physics}",
    eprint = "2410.17137",
    archivePrefix = "arXiv",
    primaryClass = "physics.ins-det",
    journal = "Eur. Phys. J. C",
    volume = "85",
    pages = "1192",
    year = "2025"
}

@article{Billard2014,
    author = "Billard, J. and Strigari, L. and Figueroa-Feliciano, E.",
    title = "{Implication of neutrino backgrounds on the reach of next generation dark matter direct detection experiments}",
    eprint = "1307.5458",
    archivePrefix = "arXiv",
    primaryClass = "hep-ph",
    journal = "Phys. Rev. D",
    volume = "89",
    pages = "023524",
    year = "2014"
}

@article{OHare2021,
    author = "O'Hare, Ciaran A. J.",
    title = "{New Definition of the Neutrino Floor for Direct Dark Matter Searches}",
    eprint = "2109.03116",
    archivePrefix = "arXiv",
    primaryClass = "hep-ph",
    journal = "Phys. Rev. Lett.",
    volume = "127",
    pages = "251802",
    year = "2021"
}

@article{FermiDwarf2015,
    author = "Ackermann, M. and others",
    collaboration = "Fermi-LAT",
    title = "{Searching for Dark Matter Annihilation from Milky Way Dwarf Spheroidal Galaxies with Six Years of Fermi-LAT Data}",
    eprint = "1503.02641",
    archivePrefix = "arXiv",
    primaryClass = "astro-ph.HE",
    journal = "Phys. Rev. Lett.",
    volume = "115",
    pages = "231301",
    year = "2015"
}

@article{McDaniel2024,
    author = "McDaniel, Alex and Ajello, Marco and Karwin, Christopher M. and Di Mauro, Mattia and Drlica-Wagner, Alex and S{\'a}nchez-Conde, Miguel A.",
    title = "{Legacy analysis of dark matter annihilation from the Milky Way dwarf spheroidal galaxies with 14 years of Fermi-LAT data}",
    eprint = "2311.04982",
    archivePrefix = "arXiv",
    primaryClass = "astro-ph.HE",
    journal = "Phys. Rev. D",
    volume = "109",
    pages = "063024",
    year = "2024"
}

@article{MAGICFermi2016,
    author = "Ahnen, M. L. and others",
    collaboration = "MAGIC, Fermi-LAT",
    title = "{Limits to dark matter annihilation cross-section from a combined analysis of MAGIC and Fermi-LAT observations of dwarf satellite galaxies}",
    eprint = "1601.06590",
    archivePrefix = "arXiv",
    primaryClass = "astro-ph.HE",
    journal = "JCAP",
    volume = "02",
    pages = "039",
    year = "2016"
}

@article{FermiLines2015,
    author = "Ackermann, M. and others",
    collaboration = "Fermi-LAT",
    title = "{Updated search for spectral lines from Galactic dark matter interactions with pass 8 data from the Fermi Large Area Telescope}",
    eprint = "1506.00013",
    archivePrefix = "arXiv",
    primaryClass = "astro-ph.HE",
    journal = "Phys. Rev. D",
    volume = "91",
    pages = "122002",
    year = "2015"
}

@article{DAMPEFermi2023,
    author = "Cheng, Ji-Gui and Liang, Yun-Feng and Liang, En-Wei",
    title = "{Search for the gamma-ray spectral lines with the DAMPE and the Fermi-LAT observations}",
    eprint = "2308.16762",
    archivePrefix = "arXiv",
    primaryClass = "astro-ph.HE",
    journal = "Phys. Rev. D",
    volume = "108",
    pages = "063015",
    year = "2023"
}

@article{HESSLines2018,
    author = "Abdalla, H. and others",
    collaboration = "H.E.S.S.",
    title = "{Search for $\gamma$-Ray Line Signals from Dark Matter Annihilations in the Inner Galactic Halo from 10 Years of Observations with H.E.S.S.}",
    eprint = "1805.05741",
    archivePrefix = "arXiv",
    primaryClass = "astro-ph.HE",
    journal = "Phys. Rev. Lett.",
    volume = "120",
    pages = "201101",
    year = "2018"
}

@article{HESSIGS2022,
    author = "Abdalla, H. and others",
    collaboration = "H.E.S.S.",
    title = "{Search for Dark Matter Annihilation Signals in the H.E.S.S. Inner Galaxy Survey}",
    eprint = "2207.10471",
    archivePrefix = "arXiv",
    primaryClass = "astro-ph.HE",
    journal = "Phys. Rev. Lett.",
    volume = "129",
    pages = "111101",
    year = "2022"
}

@article{CTAGC2021,
    author = "Acharyya, A. and others",
    collaboration = "CTA",
    title = "{Sensitivity of the Cherenkov Telescope Array to a dark matter signal from the Galactic centre}",
    eprint = "2007.16129",
    archivePrefix = "arXiv",
    primaryClass = "astro-ph.HE",
    journal = "JCAP",
    volume = "01",
    pages = "057",
    year = "2021"
}

@article{CTALines2024,
    author = "Abe, S. and others",
    collaboration = "CTA",
    title = "{Dark matter line searches with the Cherenkov Telescope Array}",
    eprint = "2403.04857",
    archivePrefix = "arXiv",
    primaryClass = "astro-ph.HE",
    journal = "JCAP",
    volume = "07",
    pages = "047",
    year = "2024"
}

@article{AMS2021,
    author = "Aguilar, M. and others",
    collaboration = "AMS",
    title = "{The Alpha Magnetic Spectrometer (AMS) on the International Space Station: Part II -- Results from the first seven years}",
    journal = "Phys. Rept.",
    volume = "894",
    pages = "1--116",
    year = "2021"
}

@article{ANTARES2020,
    author = "Albert, A. and others",
    collaboration = "ANTARES",
    title = "{Search for dark matter towards the Galactic Centre with 11 years of ANTARES data}",
    eprint = "1912.05296",
    archivePrefix = "arXiv",
    primaryClass = "astro-ph.HE",
    journal = "Phys. Lett. B",
    volume = "805",
    pages = "135439",
    year = "2020"
}

@article{SuperK2020,
    author = "Abe, K. and others",
    collaboration = "Super-Kamiokande",
    title = "{Indirect search for dark matter from the Galactic Center and halo with the Super-Kamiokande detector}",
    eprint = "2005.05109",
    archivePrefix = "arXiv",
    primaryClass = "hep-ex",
    journal = "Phys. Rev. D",
    volume = "102",
    pages = "072002",
    year = "2020"
}

@article{IceCube2023,
    author = "Abbasi, R. and others",
    collaboration = "IceCube",
    title = "{Search for neutrino lines from dark matter annihilation and decay with IceCube}",
    eprint = "2303.13663",
    archivePrefix = "arXiv",
    primaryClass = "astro-ph.HE",
    journal = "Phys. Rev. D",
    volume = "108",
    pages = "102004",
    year = "2023"
}

@article{KM3NeT2025,
    author = "Aiello, S. and others",
    collaboration = "KM3NeT",
    title = "{First searches for dark matter with the KM3NeT neutrino telescopes}",
    eprint = "2411.10092",
    archivePrefix = "arXiv",
    primaryClass = "astro-ph.HE",
    journal = "JCAP",
    volume = "03",
    pages = "058",
    year = "2025"
}

\end{document}